\documentclass[aps,prl,twocolumn,10pt,longbibliography,floatfix,raggedbottom,superscriptaddress]{revtex4-2}
\usepackage{amsmath,amssymb,amsfonts,float,epsfig,epstopdf,color,verbatim,tabularx,multirow,appendix}
\usepackage[T1]{fontenc}
\usepackage{newtxtext}
\usepackage{newtxmath}
\usepackage{bm}

\usepackage{graphicx}
\usepackage{xcolor}
\usepackage{dcolumn}
\usepackage{bm}
\usepackage{amsmath}
\usepackage{xspace}
\usepackage{time}
\usepackage{comment}
\usepackage{wrapfig}
\usepackage{textgreek}
\usepackage{color}
\definecolor{LinkColor}{rgb}{0.256,0.439,0.588}
\usepackage{xr}
\usepackage{hyperref}
\usepackage[nameinlink]{cleveref}
\usepackage{enumitem}
\hypersetup{
colorlinks=true,
citecolor=LinkColor,
linkcolor=LinkColor,
urlcolor=LinkColor
}

\usepackage{amsmath}
\usepackage{mathtools}
\usepackage{amsfonts}
\usepackage{bm}
\usepackage{amssymb}

\usepackage{newtxmath}

\usepackage[thinlines]{easytable}
\usepackage{booktabs}

\usepackage{color}
\usepackage{xcolor}
\definecolor{darkblue}{rgb}{0.0, 0.0, 0.45}
\definecolor{darkred}{rgb}{0.64, 0.0, 0.0}
\definecolor{blue}{rgb}{0.2, 0.3, 0.85}
\definecolor{red}{rgb}{0.2, 0.3, 0.85}
\definecolor{darkgreen}{rgb}{0.0, 0.5, 0.0}
\usepackage{todonotes}
\usepackage{booktabs}
\usepackage{multirow}

\usepackage{color}
\usepackage{xcolor}
\definecolor{blue}{rgb}{0.25, 0.3, 0.95}

\definecolor{red}{rgb}{1,0,0}
\definecolor{darkgreen}{rgb}{0.0, 0.5, 0.0}

\usepackage{braket}
\usepackage{graphicx}

\usepackage{tikz}
\usepackage{textcomp}
\usepackage{orcidlink}

\usepackage{xcolor}

\definecolor{verylightgrey}{rgb}{0.75,0.75,0.75}
\definecolor{darkblue}{rgb}{0.0,0.0,0.55}

\def\be{\begin{equation}}
\def\ee{\end{equation}}
\def\bea{\begin{eqnarray}}
\def\eea{\end{eqnarray}}

\begin{document}
\title{Bulk Strong Zero Modes at Infinite-Randomness Criticality}
\author{Saurav Kantha \orcidlink{0009-0008-5559-5044}}
\email{skantha@irsamc.ups-tlse.fr}
\affiliation{Univ. Toulouse, CNRS, Laboratoire de Physique Th\'eorique, Toulouse, France}
\author{C\'ecile Monthus \orcidlink{0000-0002-4356-4493}}
\affiliation{Universit\'e Paris-Saclay, CNRS, CEA, Institut de Physique Th\'eorique, 91191 Gif-sur-Yvette, France}
\author{Nicolas Laflorencie\,\orcidlink{0000-0001-8634-1006}}
\email{nicolas.laflorencie@cnrs.fr}
\affiliation{Univ. Toulouse, CNRS, Laboratoire de Physique Th\'eorique, Toulouse, France}

\date{\today}

\begin{abstract}
Majorana zero modes are conventionally a hallmark of gapped topological phases, bound to the edges of the system and lost at criticality. Here we show that disorder can overturn both expectations: at the infinite-randomness critical point of the random transverse-field Ising chain, the Majorana zero modes are typically localized deep in the bulk. The associated spin degrees of freedom keep memory of their initial polarization at infinite temperature for times that grow stretched-exponentially with system size. In each sample, these sites can be read off directly from the disorder configuration as the extremal points of an associated random walk. Combining this geometric picture with the strong-disorder renormalization group, we predict the probabilities of finding such long-lived bulk spins, confirmed with exact numerics on large chains. Our results reveal the persistence of {\it{bulk}} local quantum memory at a gapless quantum critical point induced solely by the disorder.
\end{abstract}

\maketitle

As quantum many-body systems approach thermal equilibrium, information initially localized in a small region spreads across many degrees of freedom outside it. This is usually accompanied by extensive growth of entanglement between the constituent subsystems resulting in non-local correlations. This can however fail to happen for several reasons. For example strong disorder can drive the system into a many-body localized (MBL) \cite{gornyi_interacting_2005,basko_metalinsulator_2006,nandkishoreManyBodyLocalization2015,Monthus2018JPA,alet_many-body_2018,abanin_many-body_2019,sierant_many-body_2025} regime where it can remain unequilibrated over arbitrarily long timescales~\cite{Serbyn_quench_PRB_2014,luitz_absence_2020}. It is also possible in a class of Hamiltonians that a single or a few special degrees of freedom keep the information of their initial state localized even when the rest of the system undergoes thermal quantum dynamics. One mechanism by which this is possible is if a local degree of freedom overlaps significantly with a conserved operator~\cite{mazur_nonergodicity_1969,suzuki_ergodicity_1971}. A particularly illustrative case of this is a spin chain that admits a strong zero mode (SZM). 
Defined for open boundary conditions, a SZM operator commutes with the Hamiltonian up to corrections exponentially small in the system size, anticommutes with a discrete symmetry of the Hamiltonian (e.g. the parity $\mathcal{P}$), and remains normalizable in the thermodynamic limit~\cite{fendleyParafermionicEdgeZero2012,fendleyStrongZeroModes2016}. The simplest example is the transverse-field Ising chain with open boundaries: in its ordered phase, there is one exponentially localized SZM at each edge of the chain. As a consequence, the edge spins, which have a finite overlap with these operators, retain $\mathcal{O}(1)$ infinite-temperature autocorrelations up to times that grow exponentially with the chain length~\cite{kempLongCoherenceTimes2017,kempSymmetryEnhancedBoundary2020}.

\begin{figure}
  \centering
\includegraphics[width=1\columnwidth]{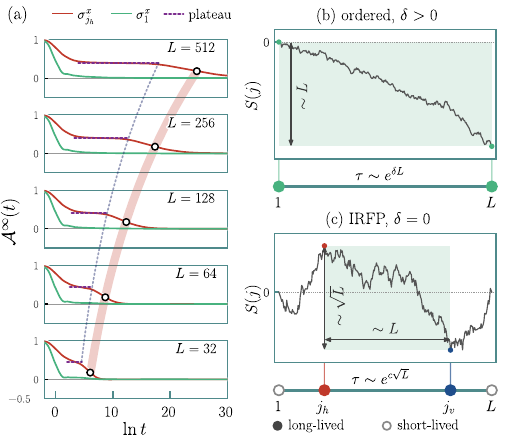}
  \caption{(a) Disorder-averaged infinite-temperature autocorrelators at the IRFP for boundary spin (green curve) and the hill-spin (red curve), with the dashed horizontal lines showing the plateau. The dotted curve is a fit of its end-point that grows as $\sqrt{L}$. The red band shows the fitting curve $\overline{\ln\Delta_{p,\text{IRFP}}^{-1}} = a\sqrt{L} + b$ and the circles mark the data points. The number of samples used is $10^4$. (b) A typical random walk realization in the ordered phase. (c) A typical HV class random walk at the IRFP, the green shaded region shows the maximal drawdown in each case.}
  \label{fig:autocorr_hill}
\end{figure}

Beyond the clean Ising chain~\cite{LIEB1961407,PFEUTY197079} and free-Majorana chains~\cite{Kitaev2001,verresen2018topology},
SZMs have been shown to exist in some (integrable) interacting ~\cite{fendleyStrongZeroModes2016,essler_strong_2025,gehrmann2026exactstrongzeromodes,moudgalya_strong_2026}, driven \cite{mukherjee_emergent_2024,vernier_strong_2024} and disordered systems~\cite{huseLocalizationprotectedQuantumOrder2013,ling_disorder_2024,kantha_strong_2026,fortin_finite_2026}. The notion of SZMs has also been extended from physical edges to interfaces between two phases, where their existence and stability depend sensitively on the phases on either side~\cite{olundBoundaryStrongZero2023}.
In certain non-integrable interacting spin systems, boundary spins can have persistent autocorrelation for long but finite coherence times in the thermodynamic limit through a mechanism known as prethermalization~\cite{berges_prethermalization_2004,abaninRigorousTheoryManyBody2017,elsePrethermalStrongZero2017,Yates2020,Tausendpfund2025}. The boundary operators in this case are called ``almost-SZM'' and their commutator with the Hamiltonian is controlled by the interaction strength.  In each of these cases, zero modes exist exclusively in the magnetically ordered phase of the respective spin chains. Edge-state physics is also known at criticality: protected zero-energy boundary modes can occur at transitions between symmetry-protected topological phases even without a bulk gap~\cite{verresen2018topology,scaffidi2017gapless,verresen2021gapless}, and at symmetry-enriched infinite-randomness fixed points~\cite{duque_topological_2021}. However, these are \emph{not} SZMs, as they are {\emph{ground-state}} boundary-localized modes, not associated 
to an operator commuting with the Hamiltonian across the whole spectrum~\footnote{For the clean critical quantum Ising chain, the SZM operator at the $(1+1)D$ Ising criticality is neither exponentially localized nor normalizable, while its commutator with the Hamiltonian decays only algebraically with system size~\cite{laflorencieUniversalSignaturesMajorana2023}}.

Randomness can drastically change this picture. The critical point of the random transverse-field Ising chain (RTFIC) is an infinite-randomness fixed point (IRFP)~\cite{griffiths_nonanalytic_1969,fisher_random_1992,fisherCriticalBehaviorRandom1995, youngNumericalStudyRandom1996, pich_critical_1998, motrunichInfiniterandomnessQuantumIsing2000,Motrunich2001PRB,igloiExactRenormalizationRandom2002}, which supports SZM-like operators of a different nature. As we show in this Letter, at the IRFP, a typical realization admits two normalizable operators that are marginally localized (stretched-exponentially) at lattice sites {\it{inside the bulk}}, commute with the Hamiltonian up to an error that also decays stretched-exponentially in the system size and anti-commute with the parity operator. These \emph{bulk SZMs} relax Fendley's exponential bound: the commutator still vanishes faster than any power of $L$.
\begin{figure}[t]
  \centering
  \includegraphics[width=\columnwidth]{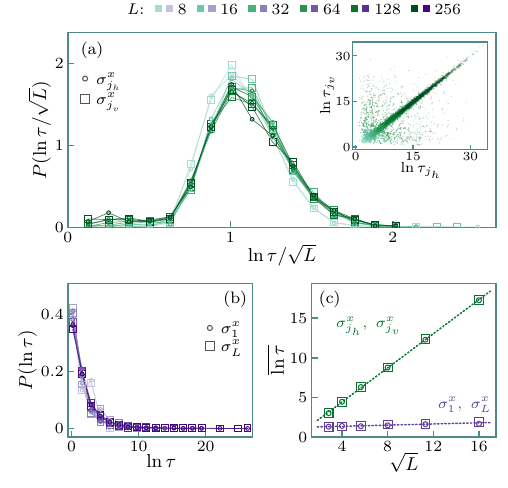}
  \caption{Results for the HV class: 
    (a) Distribution of the rescaled coherence time $(\ln\tau)/\sqrt{L}$ showing a collapse for different system sizes shown by shades of green. The circles correspond to spins at the hill site and the squares correspond to the spin at the valley site. Inset: scatterplot of log of coherence times of hill site and valley site in the HV case (b) Distribution of coherence times for boundary spins showing no growth with $L$. (c) Disorder averaged log of the coherence time showing the typical coherence time for the hill/valley site (green) and the boundary site (purple).}
  \label{fig:main_fig_HV}
\end{figure}
As a remarkable consequence of their existence, we show that in a typical realization at least one of the spins at their localization centres retains an $\mathcal{O}(1)$ infinite-temperature autocorrelation for a timescale that grows stretched-exponentially with the size of the system, see Fig.~\ref{fig:autocorr_hill}. Using the strong disorder renormalization group (SDRG) \cite{igloiExactRenormalizationRandom2002,fisherCriticalBehaviorRandom1995,Motrunich2001PRB,igloiStrongDisorderRG2005}, we estimate the probabilities of a realization with both spins, only one spin or no spin having such a long coherence time and find that the probability of the first two is overwhelmingly larger than the last one, with weak dependence on the way disorder is sampled.
\vskip 0.1cm
\noindent \textbf{\textit{Main results.}} We consider the RTFIC  with open boundaries, described by the Hamiltonian
\begin{align}
    \label{eq:random_ising_hamiltonian}
    H = -\sum_{j=1}^{L-1}X_ j \sigma^x_j\sigma^x_{j+1} - \sum_{j=1}^{L}h_j\sigma^z_j,
\end{align}
where $X_i$ and $h_i$ are independent random numbers (chosen positive without loss of generality). The model has a global parity symmetry represented by the operator $\mathcal{P}=\prod_{j=1}^{L}\sigma^z_j$.
The tuning parameter $\delta = \overline{\ln X} - \overline{\ln h}$, where $\overline{(\hspace{0.3cm}\rule{0pt}{1ex})}$ denotes the average over disorder, controls the phase diagram of the RTFIC, which consists of a $\mathbb{Z}_2$ symmetry-broken  eigenstates order~\cite{huseLocalizationprotectedQuantumOrder2013} for $\delta>0$ and a disordered phase for $\delta<0$, separated by the IRFP at $\delta=0$.  Throughout the Letter, we will use \textit{microcanonical criticality}~\cite{dharEnsembleDependenceRandom2003,monthusFinitesizeScalingProperties2004a,Igloi_finite-size_2007} i.e. we enforce the constraint $\delta=0$ at the level of each individual sample. The microcanonical constraint correlates the disorder variables within each sample but leaves our main results qualitatively unchanged; the unconstrained canonical case is also discussed at the end.

For each realization of Eq. \eqref{eq:random_ising_hamiltonian}, we define a random walk
\begin{align}
    \label{eq: random_walk}
    S(j) &= \sum_{i\leq j} \ln h_i - \sum_{i<j}\ln X_i
\end{align}
and identify  the special sites $j_h$ (hill) and $j_v$ (valley) as
\begin{align}
    &j_h = \text{argmax}_{j} \tilde{S}(j)\hspace{0.3cm}\text{ and }\hspace{0.3cm}j_v = \text{argmin}_{j} S(j)
\end{align}
where $\tilde{S}(j) = S(j)-\ln h_j$, see Fig.~\ref{fig:autocorr_hill} (c). A central quantity to this work is the infinite-temperature spin autocorrelator 
\begin{align}
    \label{eq: autocorrelator}
\mathcal{A}^{\infty}_j(t) = 2^{-L}\sum_{n=1}^{2^L}\braket{n|{\rm{e}}^{iHt}\sigma^x_{j}{\rm{e}}^{-iHt}\sigma^x_j|n},
\end{align}
which can be evaluated anywhere in the chain, but more interestingly either at the open ends $j=1,L$, or at the special (hill, valley) sites $j=j_h, j_v$. Its long time behavior is controlled by the coherence time $\tau_j$, which can be identified as the width of the plateau of $\mathcal{A}^{\infty}_j(t\gg 1)$, see Fig.~\ref{fig:autocorr_hill} (a).

Our main finding is that at the IRFP, the long-time behavior of $\mathcal{A}^{\infty}_j$ is strongly correlated to the order in which $j_h$ and $j_v$ appear in a given realization. Each sample of the RTFIC Eq.~\eqref{eq:random_ising_hamiltonian} falls into one of the following two families:

\textit{(i) Hill-Valley} (HV): This class is comprised of all realizations for which $j_h<j_v$, see Fig.~\ref{fig:autocorr_hill}(c) for a typical random walk trajectory $S(j)$. 
Fig.~\ref{fig:main_fig_HV} shows the statistics of the coherence times of the bulk spins $\sigma^x_{j_h}$,$\sigma^x_{j_v}$ and the boundary spins $\sigma^x_{1,L}$. Fig.~\ref{fig:main_fig_HV} (a) unambiguously shows the stretched-exponential growth of $\tau_{\text{hill}}$ represented by a  clear collapse of the distributions of $\ln\tau_{\text{hill}}$ for different system sizes when rescaled by $L^{-1/2}$. The distinctive feature of the samples in this class\textemdash   having two long-lived spins in the bulk\textemdash is shown by the strong correlation between $\tau_{\text{hill}}$ and $\tau_{\text{valley}}$, in the inset of Fig. \ref{fig:main_fig_HV}(a). In stark contrast, the coherence times for the boundary spins shown in Fig. \ref{fig:main_fig_HV}(c) are very small and show no growth with system size.

\begin{figure}
  \centering
  \includegraphics[width=1\columnwidth]{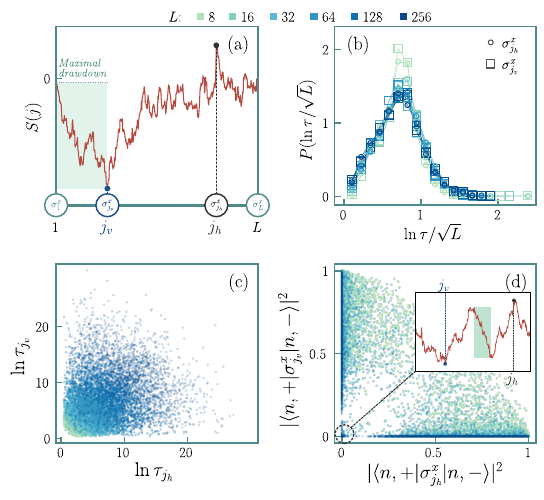}
  \caption{Results for the VH class.
  (a)~Random walk $S(j)$ of a typical VH sample, with the valley
  $j_v$ to the left of the hill $j_h$. The region of maximal drawdown
  (shaded) is the descent $1\to j_v$.
  (b)~Distribution of the scaled coherence time $\ln\tau/\sqrt{L}$ of the
  hill ($\sigma^x_{j_h}$, circles) and valley ($\sigma^x_{j_v}$, squares)
  spins.
  (c)~Scatter plot of $\ln\tau_{j_h}$ versus $\ln\tau_{j_v}$, one point per
  sample.
  (d)~Scatter plot of the spectral weights $|M_{j_h}|^2$ and $|M_{j_v}|^2$ of the hill
  and valley spins. Circled: samples in which neither spin carries
  the weight. Inset: an example VH walk of this kind, where the largest drawdown (shaded) lies between a secondary maximum and a secondary
  minimum inside $(j_v, j_h)$.
  Colors in (b)--(d) denote $L$ (legend at top).}
  \label{fig:vh}
\end{figure}

(ii) \textit{Valley-Hill} (VH): 
Conversely to the HV case, the samples in this class have $j_v<j_h$, a typical realization of a VH random walk is shown in Fig.~\ref{fig:vh} (a). Similar to the HV case, Fig.~\ref{fig:vh}(b) shows that both $\tau_{\text{hill}}$ and $\tau_{\text{valley}}$ scale stretched-exponentially in this class as well. However, in contrast to the HV case, the coherence times are uncorrelated, see Fig.~\ref{fig:vh}(c) and the magnitudes of the autocorrelator at late times for the hill and the valley spins are strongly anti-correlated resulting in only one of them having an $\mathcal{O}(1)$ value of $\mathcal{A}^{\infty}(t)$ at late times, see Fig.~\ref{fig:vh}(d).
Within the VH class, there is a small subset of rare samples for which neither of the spins retain $\mathcal{O}(1)$ value of $\mathcal{A}^{\infty}(t)$. A typical realization of such samples is shown in Fig.~\ref{fig:vh}(d) inset.

Using the SDRG, we compute analytically the fraction of samples belonging to each of these classes at the IRFP and show the results in Table \ref{table: sdrg_summary}.
\begin{table}[t]
\begin{ruledtabular}
\begin{tabular}{lcccc}
 & $(\mathcal{F}_l,\mathcal{F}_r)$ & \#Long-lived spins & micro. & canon.\\ \hline
HV & $(1,1)$          & 2 & $1/2$   & $1/2$\\
\multirow{2}{*}{VH} & $(1,0)\,{\rm{or}}\,(0,1)$  & 1 & $0.488$ & $2\ln 2-1$\\
   & $(0,0)$          & 0 & $0.012$ & $\tfrac32-2\ln 2$\\
\end{tabular}
\end{ruledtabular}
\caption{Summary of results: Different classes, their respective fidelity values, number of long-lived spins, and fraction of such samples calculated with SDRG at the IRFP for the microcanonical (see Sup.~Mat. Eqs.~\eqref{eq:micro_p11}, \eqref{pmicroUzeroL01} and \eqref{pmicroUzeroL00}) and the canonical ensembles (see Sup.~Mat. Eqs.~\eqref{eq:can_p11}, \eqref{eq:can_p01} and \eqref{eq:can_p00}); $2\ln2-1\simeq0.386$ and $\tfrac32-2\ln2\simeq0.114$.}
    \label{table: sdrg_summary}
\end{table}
In the remainder of this Letter, we elaborate on how the mechanism leading to such long coherence times can be understood in terms of the random walk, SZMs and their relation to low-energy excitations.

\vskip 0.1cm
\noindent \textbf{\textit{Random walk.}} We begin by discussing the properties of the random walk $S(j)$ defined in Eq.~\eqref{eq: random_walk}. In the context of random spin chains, mappings to random walks have facilitated the study of several important properties both at criticality and away from it~\cite{igloiRandomTransverseIsing1998,roberts_infinite_2021}. For the RTFIC, the random walk of Eq.~\eqref{eq: random_walk} is a convenient way to keep track of field-dominated and bond-dominated regions\textemdash
the envelope of $S(j)$ increases in a field dominated region and decreases in a bond dominated region. Since each increment $S(j+1)-S(j)$ remains an independent random variable, any realization of the random walk can be characterized by its mean drift and fluctuations about the mean drift as $S(j) = -j\delta + B(j) + \overline{\ln X}$
where the first term $j\delta$ characterizes the drift of the random walk and $B(j)$
characterizes the fluctuations. By construction $B(L)=0$. Assuming that the variance $\sigma^2 = \text{var}(\ln X) + \text{var}(\ln h)$ is finite, $B(j) \propto \sigma\sqrt{j}$ sufficiently away from the boundaries. The crossover from a drift-dominated to the fluctuation-dominated regime occurs at a system size $L_{\delta} \sim \sigma^2/\delta^2$. 

Since $\tilde{S}(j)$ differs from $S(j)$ by an $\mathcal{O}(1)$ term $\ln h_j$, its statistical properties are identical to that of $S(j)$. We show below how the random walks $S(j)$ and $\tilde{S}(j)$ naturally occur in the construction of SZMs for the RTFIC.
\vskip 0.1cm
\noindent  \textbf{\textit{Strong Zero Modes.}} 
Following Fendley~\cite{fendleyParafermionicEdgeZero2012,fendleyStrongZeroModes2016}, besides being localized at the boundaries, an SZM operator $\Psi$ has three defining properties~\footnote{At the IRFP, property 1 is relaxed to $\lVert[H,\Psi]\rVert\sim\exp(-c\sqrt{L})$, which still vanishes faster than any power of $L$, and the localization is inside the bulk.}:
 \begin{enumerate}[itemsep=-5pt, topsep=2pt]
    \item Exponentially small commutator with the Hamiltonian, $\lVert[H,\Psi]\rVert\sim\exp(-L/\xi)$, for $\xi>0$
    \item Anti-commutation with the parity operator,$\{\Psi,\mathcal{P}\}=0$ 
    \item Normalizability in the thermodynamic limit,
     $\lim_{L\rightarrow\infty}\Psi^2 = 1$.
  \end{enumerate}
The RTFIC admits two SZM operators in its ordered phase~\cite{kantha_strong_2026}. Defining the deviations of the random walk from their extremal values as
\begin{align}
    \label{eq: szm_coeffs}
    \tilde{D}(j)  =\tilde{S}(j_h) - \tilde{S}(j) \hspace{0.25cm}\text{ and }\hspace{0.25cm}
    D(j) = S(j)-S(j_v),
\end{align}
they can be expressed as \cite{kantha_strong_2026}

\begin{equation}
\label{szm_ising}
\begin{aligned}
    \Psi_{l} &= \frac{1}{\mathcal{N}_l}\Bigg[\sum_{j=1}^L e^{-\tilde{D}(j)}
    \Bigg(\prod_{k<j}\sigma^z_k\Bigg) \sigma^x_j\Bigg] \\
    \Psi_{r} &= \frac{-i}{\mathcal{N}_r}\Bigg[\sum_{j=1}^L e^{-D(j)}
    \Bigg(\prod_{k\leq j}\sigma^z_k\Bigg) \sigma^x_j\Bigg].
\end{aligned}
\end{equation}
Note that each term in Eq.~\eqref{szm_ising} is parity-odd, therefore $\Psi_{l,r}$ trivially satisfy $\{\Psi_{l,r},\mathcal{P}\}=0$. The convergence of the normalization factors $\mathcal{N}_{l} = \sqrt{\sum_{j=1}^L e^{-2\tilde{D}(j)}}$ and $\mathcal{N}_{r} = \sqrt{\sum_{j=1}^L e^{-2D(j)}} $
 in the thermodynamic limit determines whether $\Psi_{l,r}$ are normalizable or not.  The commutation relations of $\Psi_{l,r}$ with the Hamiltonian are 
\begin{align}
    \label{eq:szm_commutator_a}
    \lVert[H, \Psi_{l}]\rVert = \frac{2|h_L|e^{-\tilde{D}(L)}}{\mathcal{N}_l},  \hspace{0.1cm}
    \lVert[H, \Psi_{r}]\rVert = \frac{2|h_1|e^{-D(1)}}{\mathcal{N}_r}
\end{align}
For each disorder realization, $j_h$ and $j_v$ are the localization centers of the left and the right SZM operators respectively and their spatial spread, as well as their commutativity with the Hamiltonian are governed by the deviations of the random walk from its extremal values. 
\vskip 0.1cm

\begin{figure}

  \centering
  \includegraphics[width=1\columnwidth]{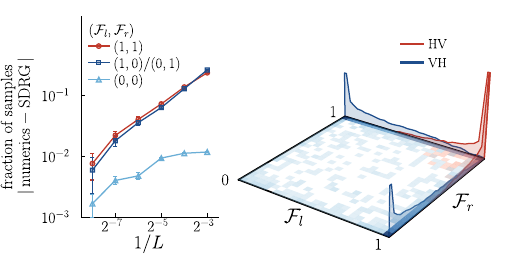} 
  \caption{Left: Difference between exact numerics and SDRG predictions for the fraction of samples from different classes at the IRFP on a log-log scale, for the microcanonical ensemble. Right: 3d histogram of the points $(\mathcal{F}_l,\mathcal{F}_r)$ for the HV and VH classes continued on the  $(\mathcal{F}_l,\mathcal{F}_r)$ plane as heatmap.}
  \label{fig:sdrg_numerics_comparison}
\end{figure}

\noindent \textbf{\textit{Parity pairs, parity gap and fidelity.}}
The random Ising Hamiltonian \eqref{eq:random_ising_hamiltonian} can be mapped, via the Jordan-Wigner transformation, onto a free-fermion Kitaev chain Hamiltonian of the form 
\begin{align}
    \label{eq: majorana_hamiltonian}
    H_{M} = i\Bigg(\sum_{j=1}^{L-1}X_j b_j a_{j+1} + \sum_{j=1}^L h_j a_jb_j\Bigg)
\end{align}
where the Majorana operators $a_j,b_j$ satisfy the algebra $\{a_i,a_j\} = \{b_i,b_j\} = 2\delta_{ij}$ and $\{a_i,b_j\}=0$. The mapping establishes a one-to-one correspondence between the phases of the two Hamiltonians where the ordered phase ($\delta>0$) of the RTFIC corresponds to the topologically non-trivial phase of the Kitaev chain~\cite{Kitaev2001}. 
The many-body spectra of the RTFIC and the Kitaev chain are identical and can be constructed by simply occupying the single-particle eigenstates of the latter. We define \textit{parity pairs} to be any pair of many-body eigenstates $\ket{n,+}$ and $\ket{n,-}$ with parity $\pm 1$ and energy eigenvalues $E_n^{\pm}$ differing only in the occupation of the lowest-energy single-particle eigenstate.
We define the difference of their energies as the \textit{parity gap} $\Delta_p = |E_n^{+}-E_n^{-}|$ which is independent of $n$ because of the free-fermionic nature of Hamiltonian \eqref{eq: majorana_hamiltonian}. 
In terms of the parity pairs, the many-body marker for SZMs
\begin{align}
    \label{eq: fidelities}
    \mathcal{F}_{l,r} = |\braket{{n,+}|\Psi_{l,r}|n,-}|
\end{align}
introduced in~\cite{laflorencieUniversalSignaturesMajorana2023} as \textit{SZM fidelity} faithfully captures the presence (absence) of SZMs in the ordered (paramagnetic) phase where its disorder-averaged value approaches $1$ ($0$), see Ref.~\cite{kantha_strong_2026}. 
Using SDRG (see Sup.Mat.) the fidelities $\mathcal{F}_{l,r}$ can be expressed in terms of the random walks $\tilde{S}(j)$ and $S(j)$ as 
\begin{align}
    \label{eq: fidelity_maximal_drawdown}
    \mathcal{F}_l \simeq e^{-(\tilde{S}(j_h)-\tilde{S}(\ell^*))} \hspace{0.6cm} \mathcal{F}_r \simeq e^{-(S(r^*)-S(j_v))}
\end{align}
where  $\ell^*$ and $r^*(>\ell^*)$ are defined to be the lattice sites such that $\tilde{S}(\ell^*)-S(r^*)$ is maximized over the chain. Up to the $\mathcal{O}(1)$ term $\ln h_{\ell^*}$, this difference corresponds to the \textit{maximal drawdown}\textemdash the largest positive difference between initial and final values in an interval\textemdash of the random walk $S(j)$.
Further, $\ell^*$ and $r^*$ are the boundaries of the last surviving cluster. With the main theoretical ideas established, we discuss the dynamics of the hill and valley spins at the IRFP, preceded by a brief discussion of the  ordered regime.
\vskip 0.1cm
\noindent \textbf{\textit{Long coherence of boundary spins in the ordered regime.}}
We begin by rewriting the infinite-temperature autocorrelator of Eq.~\eqref{eq: autocorrelator} in the K\"all\'en‚ÄìLehmann spectral representation
\begin{align}
    \label{eq: autocorr_spectral}
    \mathcal{A}^{\infty}_j(t) = 2^{-L}\sum_{m=1}^{2^{L}}\sum_{n=1}^{2^L}|\braket{m|\sigma^x_j|n}|^2 e^{i(E_n-E_m)t}
\end{align}
At late times ($t\gg 1/X_{\rm typ}$), the autocorrelator is dominated by nearly degenerate pairs of eigenstates with significant matrix elements of $\sigma^x_j$ between them. Since $\sigma^x_j$ is parity-odd, only pairs of eigenstates with opposite parities contribute to the autocorrelation. The smallest energy splitting between two eigenstates of opposite parity in the RTFIC is given by the parity gap $\Delta_p$. Thus, at late times, the autocorrelator in Eq. \eqref{eq: autocorr_spectral} takes the form
\begin{align}
    \label{eq: autocorr_late_times}
    \mathcal{A}^{\infty}_j\left(t \gg \frac{1}{X_{\rm typ}}\right) \approx 2^{1-L}\sum_{n=1}^{2^{L-1}} \braket{n,-|\sigma^x_j|n,+}^2 \cos \left(\Delta_p t\right)
\end{align}
In the positive-drift ($\delta>0$) dominated regime,  a typical realization of the random walk $S(j)$ has a linearly decaying envelope over the entire chain. Consequently, $j_h\approx 1$ and  $j_v \approx L$, thus the region of its maximal drawdown coincides with the full chain giving $\ell^*=j_h$ and $r^*=j_v$, a case illustrated in  Fig.~\ref{fig:autocorr_hill} (b).
It then follows from Eq.~\eqref{eq: fidelity_maximal_drawdown} that in this regime $\mathcal{F}_{l,r}=1$, as expected~\cite{kantha_strong_2026}. 
The deviations $\tilde{D}(j)$ and $D(j)$ are of the order of $\delta|j-j_{h,v}|$ respectively, 
making $\Psi_{l,r}$ exponentially localized at the left and the right edges of the chain respectively with typical localization lengths $\propto \delta^{-1}$~\cite{kantha_strong_2026}. The leading order contributions to $\Psi_{l,r}$ thus come from the edge spins $\sigma^x_{1,L}$ respectively. Since the fidelities $\mathcal{F}_{l,r}=1$ in this phase, it follows from their definitions in Eq. \eqref{eq: fidelities} that the matrix elements $\braket{n,+|\sigma^x_{1,L}|n,-}$ are $\mathcal{O}(1)$, contributing dominantly to the infinite-temperature autocorrelator at timescales $\tau\sim \Delta^{-1}_p\sim e^{\delta L}$. 
%
\vskip 0.1cm
\noindent \textbf{\textit{Consequences for the IRFP.}}
At the critical point, the random walks $S$ and $\tilde{S}$ are fluctuation-dominated for all system sizes. In contrast to the ordered phase, in a typical sample, they have no monotonic envelopes spanning the chain, but rather have large positive and negative deviations occurring within the bulk before returning to their initial values at the end of the chain up to a small boundary correction $\ln h_L$.
For a system of size $L$, the average values of the global maximum $\tilde{S}(j_h)$ and the global minimum $S(j_v)$ scale as $\sqrt{L}$. The average number of steps that the random walk needs to reach a deviation of the order of $\sqrt{L}$ starting from $j=1$ is of the order of $L$. Because the typical difference $\tilde{S}(j_h) - S(j_v)$ is also of $\mathcal{O}(\sqrt{L})$, the average distance between the extremal points $j_h$ and $j_v$ is of the order of $L$. It follows from the same reasoning that the average values of $\tilde{D}(L)$ and $D(1)$ scale as $\sqrt{L}$ with the system size. Therefore, in a typical sample at the IRFP, the operators $\Psi_{l,r}$ are normalizable, stretched-exponentially-localized at the bulk sites $j_h$ and $j_v$ respectively, and commute with the Hamiltonian up to an error that decays stretched-exponentially with the system size: they are bulk SZMs in the sense defined above. The parity gap at the IRFP can be approximated as (see End matter)
\begin{align}
    \label{eq: parity_gap_irfp}
    \ln \Delta_{p,\rm IRFP} \simeq S(r^*)-\tilde{S}(\ell^*),
    \quad  {\overline{\ln  \left(\Delta_{p, \rm IRFP}\right)}}\propto -\sqrt{L}.
\end{align}
The slowest decaying term in the autocorrelator Eq.~\eqref{eq: autocorr_late_times} therefore has a decay-time of the order $\tau^{\rm IRFP}\sim e^{c\sqrt{L}}$, provided that the matrix elements 
   $M_{j_h,j_v} = \braket{n,+|\sigma^x_{j_h, j_v}|n,-}$
are appreciably large. This condition is satisfied only when the SZM and the lowest energy Majorana (LEM) operators (see EM) are localized at the same site i.e. $j_h=\ell^*$ and $j_v=r^*$, in which case the corresponding fidelities are equal to $1$ and the Jordan-Wigner strings appearing in the leading terms of the SZMs
\be
\Psi_{l}^{(j_h)} = \frac{1}{\mathcal{N}_l}\Big(\prod_{k<j_h}\sigma^z_k\Big)\sigma^x_{j_h}\,;\,
\Psi_{r}^{(j_v)} = \frac{-i}{\mathcal{N}_r}\mathcal{P}\Big(\prod_{k> j_v}\sigma^z_k\Big)\sigma^x_{j_v}
\ee
act on field-dominated regions $k<j_h$ and $k>j_v$. (Note that in the second equation, we use the expression of the parity operator to make this apparent). In both these regions, $\sigma^z_k$ are approximate local integrals of motion and therefore do not dephase the states $\ket{n,\pm}$ significantly. Depending on the ordering of $j_h$ and $j_v$, this can be the case for both spins, only one of the two spins or very rarely, for neither spin, resulting in the two classes introduced in the beginning:  HV and VH. 

In the HV class, see Fig.~\ref{fig:autocorr_hill} (c), the ordering $j_h<j_v$ implies that $j_h=\ell^*$ and $j_v=r^*$, thus $\Psi_{l}$ and $\Psi_{r}$ are localized at $j_h$ and $j_v$ respectively.
giving $\mathcal{F}_{l}=\mathcal{F}_{r}=1$. Furthermore, the regions $k<j_h$ and $k>j_v$ are field-dominated, hence both $M_{j_h}$ and $M_{j_v}$ are $\mathcal{O}(1)$, and the infinite-temperature autocorrelators of $\sigma^x_{j_h}$ and $\sigma^x_{j_v}$ retain this value for timescales $\ln \left(\tau^{\rm IRFP}\right) \propto {\sqrt{L}}$.

In the VH class, there are two possibilities\textemdash only one of the two spins $\sigma^x_{j_h,j_v}$ has persistent memory, or neither of them do. However, the likelihood of occurrence of the former is overwhelmingly larger than the latter, see Table \ref{table: sdrg_summary}.  In the former case, see Fig. \ref{fig:vh} (a), because of the ordering $j_h>j_v$, the region between them is field-dominated.
Hence, the boundaries of the region of largest drawdown $\ell^*$ and $r^*$ occur either to the left of $j_v$ in which case $\ell^*\neq j_h$ and $r^*=j_v$, or to the right of $j_h$ in which case $\ell^*=j_h$ and $r^*\neq j_v$. In the first case, $\mathcal{F}_r=1$ and the matrix element $M_{j_v}$ is $\mathcal{O}(1)$, whereas $\mathcal{F}_l=0$ and $M_{j_h}$ is vanishingly small. Conversely, if the largest drawdown region occurs to the right of $j_h$, we get $\mathcal{F}_l=1$, $\mathcal{F}_r=0$, therefore $M_{j_h}$ is $\mathcal{O}(1)$ and $M_{j_v}$ is very small. In both scenarios, $M_{j_h}$ and $M_{j_v}$ are strongly anti-correlated, see Fig.~\ref{fig:vh} (d) and we get only one spin with an $\mathcal{O}(1)$ valued infinite-temperature autocorrelator surviving at timescales of the order of $\tau^{\rm IRFP}$.
Finally, in some cases within the VH class, neither of the SZMs overlap with the corresponding LEMs because, in these samples, the region of maximal drawdown occurs between a secondary maximum and a secondary minimum between $j_v$ and $j_h$, see Fig.\ref{fig:vh}(d) inset, resulting in $\ell^*\neq j_h$ and $r^*\neq j_v$, vanishing fidelities $\mathcal{F}_{l,r}=0$ and short-lived infinite-temperature autocorrelations. 
Each of the above cases can be modeled within the SDRG framework (see EM and SM) by considering the possible single excursions of the renormalized random walks $S(j)$ and $\tilde{S}(j)$ outside the maximal drawdown region in the limit of the RG scale $\Omega\rightarrow 0$, resulting in the asymptotically exact values of their fractions at the IRFP shown in Table \ref{table: sdrg_summary} and Fig.~\ref{fig:sdrg_numerics_comparison}  

\vskip 0.1cm 
\noindent \textit{\textbf{A few words on experiments.}} SZM physics is relevant to current quantum simulators: Majorana-type edge modes have been observed on superconducting qubits~\cite{mi2022,shi_quantum_2023,jin2025} (see also Refs.~\cite{lutchyn2010,oreg2010,sarma2015,marra2022,dvir2023,rachel2025}). Our central observable, the infinite-temperature autocorrelator of a single bulk spin, needs only site-resolved preparation and readout. Quenched disorder is natural in Rydberg arrays, where tweezer imperfections can drive a crossover from clean Ising to infinite-randomness criticality~\cite{sotogarcia2025}, and tunable disorder has been proposed or realized in related arrays~\cite{prodius2026,li2025,yue2025,brodoloni2025}. Random-field Floquet Ising chains, which have $\pi$-pairing analogues of SZMs, offer another route~\cite{schmid2024,mockel2026}. Beyond synthetic platforms, non-magnetic doping of Ising-like XXZ magnets such as BaCo$_2$V$_2$O$_8$ cuts the chains into finite segments with open ends~\cite{faure2026}, a natural setting to look for SZM physics, although interchain couplings make the modes almost-SZMs at best.

\vskip 0.15cm 
\noindent \textit{\textbf{Discussion and Outlook.}} In this work, we reveal a dynamical property of the IRFP in the RTFIC characterized by local spins in the bulk with long coherence times that can be located for every realization simply from the information of the initial random variables. Our findings are based on a geometrical picture of the SZM-like operators that survive at the gapless critical point, and naturally allows for the classification of the realizations of RTFIC at the critical point. Using SDRG, we also predict the fractions of samples at the IRFP having two, one or zero bulk spins with such long coherence times, and find that almost all realizations host at least one such spin ($98.8\%$ in the microcanonical ensemble, $88.6\%$ in the canonical). Our study naturally opens up questions about the topological nature of IRFPs beyond the RTFIC. A particularly interesting case would be the cluster Ising chain \cite{duque_topological_2021} which exhibits symmetry-protected topological order at the IRFP. Our geometrical picture of disorder is readily adaptable to such systems. 
A central open question is the fate of these marginally localized
bulk SZMs under integrability-breaking
interactions~\cite{Gergs2016,verresen2018topology,karcherDisorderInteractionChiral2019}.
Infinite-randomness criticality survives in the ground
state~\cite{chepigaResilientInfiniteRandomness2024}, but marginal localization is argued to be generically unstable
at finite energy density~\cite{nandkishoreMarginalAnderson2014},
as found for the interacting problem~\cite{moudgalyaPerturbative2020,laflorencieTopologicalOrderRandom2022}.
We expect the hill and valley coherence times to saturate at an
interaction-dependent scale, turning bulk SZMs into almost-SZMs, a
crossover setting the window to quantum simulators.

\vskip 0.1cm
\noindent \textit{\textbf{Acknowledgments.}}
S.K. thanks A. Raikos for a careful reading of the manuscript. This work has been partly
supported by the ANR research Grant ManyBodyNet No. ANR-24-CE30-5851. We acknowledge the use of HPC re-sources from CALMIP (Grant No. 2025-P0677).

\vskip 0.15cm
{\noindent\textbf{\textit{Data availability---}}} The data supporting this study consist are available
from the authors upon reasonable request.

\bibliography{references}

@article{pich_critical_1998,
  title = {Critical Behavior and Griffiths-McCoy Singularities in the Two-Dimensional Random Quantum Ising Ferromagnet},
  author = {Pich, C. and Young, A. P. and Rieger, H. and Kawashima, N.},
  journal = {Phys. Rev. Lett.},
  volume = {81},
  issue = {26},
  pages = {5916--5919},
  numpages = {0},
  year = {1998},
  month = {Dec},
  publisher = {American Physical Society},
  doi = {10.1103/PhysRevLett.81.5916},
  url = {https://link.aps.org/doi/10.1103/PhysRevLett.81.5916}
}

@article{mazur_nonergodicity_1969,
title = {Non-ergodicity of phase functions in certain systems},
journal = {Physica},
volume = {43},
number = {4},
pages = {533-545},
year = {1969},
issn = {0031-8914},
doi = {https://doi.org/10.1016/0031-8914(69)90185-2},
url = {https://www.sciencedirect.com/science/article/pii/0031891469901852},
author = {P. Mazur}
}

@article{duque_topological_2021,
  title = {Topological and symmetry-enriched random quantum critical points},
  author = {Duque, Carlos M. and Hu, Hong-Ye and You, Yi-Zhuang and Khemani, Vedika and Verresen, Ruben and Vasseur, Romain},
  journal = {Phys. Rev. B},
  volume = {103},
  issue = {10},
  pages = {L100207},
  numpages = {6},
  year = {2021},
  month = {Mar},
  publisher = {American Physical Society},
  doi = {10.1103/PhysRevB.103.L100207},
  url = {https://link.aps.org/doi/10.1103/PhysRevB.103.L100207}
}

@article{suzuki_ergodicity_1971,
title = {Ergodicity, constants of motion, and bounds for susceptibilities},
journal = {Physica},
volume = {51},
number = {2},
pages = {277-291},
year = {1971},
issn = {0031-8914},
doi = {https://doi.org/10.1016/0031-8914(71)90226-6},
url = {https://www.sciencedirect.com/science/article/pii/0031891471902266},
author = {M. Suzuki}
}

@article{Le_Doussal_exact_2003,
   title={Exact solutions for the statistics of extrema of some random 1D landscapes, application to the equilibrium and the dynamics of the toy model},
   volume={317},
   ISSN={0378-4371},
   url={http://dx.doi.org/10.1016/S0378-4371(02)01317-1},
   DOI={10.1016/s0378-4371(02)01317-1},
   number={1-2},
   journal={Physica A: Statistical Mechanics and its Applications},
   publisher={Elsevier BV},
   author={Le Doussal, Pierre and Monthus, Cécile},
   year={2003},
   month=Jan, pages={140–198} }

@article{Schehr_extreme_2010,
doi = {10.1088/1742-5468/2010/01/P01009},
url = {https://doi.org/10.1088/1742-5468/2010/01/P01009},
year = {2010},
month = {jan},
publisher = {},
volume = {2010},
number = {01},
pages = {P01009},
author = {Schehr, Grégory and Le Doussal, Pierre},
title = {Extreme value statistics from the real space renormalization group: Brownian motion,
Bessel processes and continuous time random walks},
journal = {Journal of Statistical Mechanics: Theory and Experiment}
}

@article{mori_distribution_2020,
  title = {Distribution of the time between maximum and minimum of random walks},
  author = {Mori, Francesco and Majumdar, Satya N. and Schehr, Gr{\'e}gory},
  journal = {Phys. Rev. E},
  volume = {101},
  issue = {5},
  pages = {052111},
  numpages = {30},
  year = {2020},
  month = {May},
  publisher = {American Physical Society},
  doi = {10.1103/PhysRevE.101.052111},
  url = {https://link.aps.org/doi/10.1103/PhysRevE.101.052111}
}

@article{ledoussal_random_1999,
  title = {Random walkers in one-dimensional random environments: Exact renormalization group analysis},
  author = {Le Doussal, Pierre and Monthus, C{\'e}cile and Fisher, Daniel S.},
  journal = {Phys. Rev. E},
  volume = {59},
  issue = {5},
  pages = {4795--4840},
  numpages = {0},
  year = {1999},
  month = {May},
  publisher = {American Physical Society},
  doi = {10.1103/PhysRevE.59.4795},
  url = {https://link.aps.org/doi/10.1103/PhysRevE.59.4795}
}

@article{Redner_first_passage_2023,
title={A first look at first-passage processes},
volume={631},
ISSN={0378-4371},
url={http://dx.doi.org/10.1016/j.physa.2023.128545},
DOI={10.1016/j.physa.2023.128545},
journal={Physica A: Statistical Mechanics and its Applications},
publisher={Elsevier BV},
author={Redner, S.},
year={2023},
month=Dec, pages={128545} }

@article{young_distributions_1998,
  title = {Distributions of gaps and end-to-end correlations in random transverse-field Ising spin chains},
  author = {Fisher, Daniel S. and Young, A. P.},
  journal = {Phys. Rev. B},
  volume = {58},
  issue = {14},
  pages = {9131--9141},
  numpages = {0},
  year = {1998},
  month = {Oct},
  publisher = {American Physical Society},
  doi = {10.1103/PhysRevB.58.9131},
  url = {https://link.aps.org/doi/10.1103/PhysRevB.58.9131}
}

@article{Monthus_strong_majorana_2018,
   title={Strong disorder real-space renormalization for the many-body-localized phase of random Majorana models},
   volume={51},
   ISSN={1751-8121},
   url={http://dx.doi.org/10.1088/1751-8121/aaad14},
   DOI={10.1088/1751-8121/aaad14},
   number={11},
   journal={Journal of Physics A: Mathematical and Theoretical},
   publisher={IOP Publishing},
   author={Monthus, Cécile},
   year={2018},
   month=Feb, pages={115304} }

@article{kantha_strong_2026,
  title = {Strong zero modes in random Ising-Majorana chains},
  author = {Kantha, Saurav and Laflorencie, Nicolas},
  journal = {Phys. Rev. B},
  volume = {114},
  issue = {20},
  pages = {204205},
  numpages = {21},
  year = {2026},
  month = {Oct},
  publisher = {American Physical Society},
  doi = {10.1103/r775-vl18},
  url = {https://link.aps.org/doi/10.1103/r775-vl18}
}

@article{Kitaev2001,
  author  = {A. Yu. Kitaev},
  title   = {Unpaired Majorana fermions in quantum wires},
  journal = {Physics-Uspekhi},
  year    = {2001},
  volume  = {44},
  number  = {10S},
  pages   = {131--136},
  doi     = {10.1070/1063-7869/44/10S/S29}
}

@article{PFEUTY197079,
title = {The one-dimensional Ising model with a transverse field},
journal = {Annals of Physics},
volume = {57},
number = {1},
pages = {79-90},
year = {1970},
issn = {0003-4916},
doi = {https://doi.org/10.1016/0003-4916(70)90270-8},
url = {https://www.sciencedirect.com/science/article/pii/0003491670902708},
author = {Pierre Pfeuty},
}

@article{LIEB1961407,
title = {Two soluble models of an antiferromagnetic chain},
journal = {Annals of Physics},
volume = {16},
number = {3},
pages = {407-466},
year = {1961},
issn = {0003-4916},
doi = {https://doi.org/10.1016/0003-4916(61)90115-4},
url = {https://www.sciencedirect.com/science/article/pii/0003491661901154},
author = {Elliott Lieb and Theodore Schultz and Daniel Mattis},
}

@article{chepigaResilientInfiniteRandomness2024,
  title = {Resilient Infinite Randomness Criticality for a Disordered Chain of Interacting {{Majorana}} Fermions},
  author = {Chepiga, Natalia and Laflorencie, Nicolas},
  year = {2024},
  month = jan,
  journal = {Phys. Rev. Lett.},
  volume = {132},
  doi = {10.1103/PhysRevLett.132.056502},
  urldate = {2025-07-10},
  archiveprefix = {arXiv},
  langid = {english}
}

@article{dharEnsembleDependenceRandom2003,
  title = {Ensemble Dependence in the {{Random}} Transverse-Field {{Ising}} Chain},
  author = {Dhar, Abhishek and Young, A. P.},
  year = {2003},
  month = oct,
  journal = {Phys. Rev. B},
  volume = {68},
  doi = {10.1103/PhysRevB.68.134441},
  urldate = {2025-04-16},
  archiveprefix = {arXiv},
  langid = {english}
}

@article{abaninRigorousTheoryManyBody2017,
  author    = {Abanin, Dmitry and De Roeck, Wojciech and Ho, Wen Wei and Huveneers, Fran{\c{c}}ois},
  title     = {A Rigorous Theory of Many-Body Prethermalization for Periodically Driven and Closed Quantum Systems},
  journal   = {Communications in Mathematical Physics},
  volume    = {354},
  number    = {3},
  pages     = {809--827},
  year      = {2017},
  month     = sep,
  issn      = {1432-0916},
  doi       = {10.1007/s00220-017-2930-x},
  url       = {https://doi.org/10.1007/s00220-017-2930-x}
}

@article{berges_prethermalization_2004,
  title = {Prethermalization},
  author = {Berges, J. and Bors{\'a}nyi, Sz. and Wetterich, C.},
  journal = {Phys. Rev. Lett.},
  volume = {93},
  issue = {14},
  pages = {142002},
  numpages = {4},
  year = {2004},
  month = {Sep},
  publisher = {American Physical Society},
  doi = {10.1103/PhysRevLett.93.142002},
  url = {https://link.aps.org/doi/10.1103/PhysRevLett.93.142002}
}

@article{elsePrethermalStrongZero2017,
  title = {Prethermal {{Strong Zero Modes}} and {{Topological Qubits}}},
  author = {Else, Dominic V. and Fendley, Paul and Kemp, Jack and Nayak, Chetan},
  year = {2017},
  month = dec,
  journal = {Phys. Rev. X},
  volume = {7},
  number = {4},
  pages = {041062},
  issn = {2160-3308},
  doi = {10.1103/PhysRevX.7.041062},
  urldate = {2025-06-18},
  copyright = {https://creativecommons.org/licenses/by/4.0/},
  langid = {english}
}

@article{fendleyParafermionicEdgeZero2012,
  title = {Parafermionic Edge Zero Modes in {{Z}}{\textsubscript{n}} -Invariant Spin Chains},
  author = {Fendley, Paul},
  year = {2012},
  month = nov,
  journal = {Journal of Statistical Mechanics: Theory and Experiment},
  volume = {2012},
  number = {11},
  pages = {P11020},
  issn = {1742-5468},
  doi = {10.1088/1742-5468/2012/11/P11020},
  urldate = {2025-06-19},
  langid = {english}
}

@article{fendleyStrongZeroModes2016,
  title = {Strong Zero Modes and Eigenstate Phase Transitions in the {{XYZ}}/Interacting {{Majorana}} Chain},
  author = {Fendley, Paul},
  year = {2016},
  month = jul,
  journal = {Journal of Physics A: Mathematical and Theoretical},
  volume = {49},
  pages = {30LT01},
  issn = {1751-8113, 1751-8121},
  doi = {10.1088/1751-8113/49/30/30LT01},
  urldate = {2025-04-07},
  archiveprefix = {arXiv},
  langid = {english}
}

@article{Tausendpfund2025,
  title = {Almost strong zero modes at finite temperature},
  author = {Tausendpfund, Niklas and Mitra, Aditi and Rizzi, Matteo},
  journal = {Phys. Rev. Res.},
  volume = {7},
  issue = {2},
  pages = {023245},
  numpages = {19},
  year = {2025},
  month = {Jun},
  publisher = {American Physical Society},
  doi = {10.1103/PhysRevResearch.7.023245},
  url = {https://link.aps.org/doi/10.1103/PhysRevResearch.7.023245}
}

@article{Yates2020,
  title = {Dynamics of almost strong edge modes in spin chains away from integrability},
  author = {Yates, Daniel J. and Abanov, Alexander G. and Mitra, Aditi},
  journal = {Phys. Rev. B},
  volume = {102},
  issue = {19},
  pages = {195419},
  numpages = {15},
  year = {2020},
  month = {Nov},
  publisher = {American Physical Society},
  doi = {10.1103/PhysRevB.102.195419},
  url = {https://link.aps.org/doi/10.1103/PhysRevB.102.195419}
}

@article{fisher_random_1992,
  title = {Random transverse field Ising spin chains},
  author = {Fisher, Daniel S.},
  journal = {Phys. Rev. Lett.},
  volume = {69},
  issue = {3},
  pages = {534--537},
  numpages = {0},
  year = {1992},
  month = {Jul},
  publisher = {American Physical Society},
  doi = {10.1103/PhysRevLett.69.534},
  url = {https://link.aps.org/doi/10.1103/PhysRevLett.69.534}
}

@article{fisherCriticalBehaviorRandom1995,
  title = {Critical Behavior of Random Transverse-Field {{Ising}} Spin Chains},
  author = {Fisher, Daniel S.},
  year = {1995},
  month = mar,
  journal = {Phys. Rev. B},
  volume = {51},
  number = {10},
  pages = {6411--6461},
  issn = {0163-1829, 1095-3795},
  doi = {10.1103/PhysRevB.51.6411},
  urldate = {2025-04-09},
  copyright = {http://link.aps.org/licenses/aps-default-license},
  langid = {english}
}

@article{griffiths_nonanalytic_1969,
  title = {Nonanalytic Behavior Above the Critical Point in a Random Ising Ferromagnet},
  author = {Griffiths, Robert B.},
  journal = {Phys. Rev. Lett.},
  volume = {23},
  issue = {1},
  pages = {17--19},
  numpages = {0},
  year = {1969},
  month = {Jul},
  publisher = {American Physical Society},
  doi = {10.1103/PhysRevLett.23.17},
  url = {https://link.aps.org/doi/10.1103/PhysRevLett.23.17}
}

@article{roberts_infinite_2021,
  title = {Infinite randomness with continuously varying critical exponents in the random XYZ spin chain},
  author = {Roberts, Brenden and Motrunich, Olexei I.},
  journal = {Phys. Rev. B},
  volume = {104},
  issue = {21},
  pages = {214208},
  numpages = {26},
  year = {2021},
  month = {Dec},
  publisher = {American Physical Society},
  doi = {10.1103/PhysRevB.104.214208},
  url = {https://link.aps.org/doi/10.1103/PhysRevB.104.214208}
}

@article{huseLocalizationprotectedQuantumOrder2013,
  title = {Localization-Protected Quantum Order},
  author = {Huse, David A. and Nandkishore, Rahul and Oganesyan, Vadim and Pal, Arijeet and Sondhi, S. L.},
  year = {2013},
  month = jul,
  journal = {Phys. Rev. B},
  volume = {88},
  number = {1},
  pages = {014206},
  issn = {1098-0121, 1550-235X},
  doi = {10.1103/PhysRevB.88.014206},
  urldate = {2025-06-11},
  copyright = {http://link.aps.org/licenses/aps-default-license},
  langid = {english}
}

@article{igloiExactRenormalizationRandom2002,
  title = {Exact Renormalization of the Random Transverse-Field {{Ising}} Spin Chain in the Strongly Ordered and Strongly Disordered {{Griffiths}} Phases},
  author = {Igl{\'o}i, Ferenc},
  year = {2002},
  month = jan,
  journal = {Phys. Rev. B},
  volume = {65},
  number = {6},
  issn = {0163-1829, 1095-3795},
  doi = {10.1103/PhysRevB.65.064416},
  urldate = {2025-04-28},
  archiveprefix = {arXiv},
  langid = {english}
}

@article{igloiRandomTransverseIsing1998,
  title = {Random Transverse {{Ising}} Spin Chain and Random Walks},
  author = {Igl{\'o}i, Ferenc and Rieger, Heiko},
  year = {1998},
  month = may,
  journal = {Phys. Rev. B},
  volume = {57},
  number = {18},
  pages = {11404--11420},
  issn = {0163-1829, 1095-3795},
  doi = {10.1103/PhysRevB.57.11404},
  urldate = {2025-04-16},
  copyright = {http://link.aps.org/licenses/aps-default-license},
  langid = {english}
}

@article{igloiStrongDisorderRG2005,
  title = {Strong Disorder {{RG}} Approach of Random Systems},
  author = {Igloi, Ferenc and Monthus, Cecile},
  year = {2005},
  month = jun,
  journal = {Physics Reports},
  volume = {412},
  number = {5-6},
  doi = {10.1016/j.physrep.2005.02.006},
  urldate = {2025-04-16},
  archiveprefix = {arXiv},
  langid = {english}
}

@article{karcherDisorderInteractionChiral2019,
  title = {Disorder and Interaction in Chiral Chains: {{Majoranas}} versus Complex Fermions},
  shorttitle = {Disorder and Interaction in Chiral Chains},
  author = {Karcher, J. F. and Sonner, M. and Mirlin, A.~D.},
  year = {2019},
  month = oct,
  journal = {Phys. Rev. B},
  volume = {100},
  number = {13},
  pages = {134207},
  issn = {2469-9950, 2469-9969},
  doi = {10.1103/PhysRevB.100.134207},
  urldate = {2025-04-07},
  langid = {english}
}

@article{kempLongCoherenceTimes2017,
  title = {Long Coherence Times for Edge Spins},
  author = {Kemp, Jack and Yao, Norman Y and Laumann, Christopher R and Fendley, Paul},
  year = {2017},
  month = jun,
  journal = {Journal of Statistical Mechanics: Theory and Experiment},
  volume = {2017},
  number = {6},
  pages = {063105},
  publisher = {{IOP Publishing and SISSA}},
  issn = {1742-5468},
  doi = {10.1088/1742-5468/aa73f0},
  urldate = {2025-04-07},
  langid = {english}
}

@article{kempSymmetryEnhancedBoundary2020,
  title = {Symmetry Enhanced Boundary Qubits at Infinite Temperature},
  author = {Kemp, Jack and Yao, Norman Y. and Laumann, Chris R.},
  year = {2020},
  month = nov,
  journal = {Phys. Rev. Lett.},
  volume = {125},
  number = {20},
  issn = {0031-9007, 1079-7114},
  doi = {10.1103/PhysRevLett.125.200506},
  urldate = {2025-06-18},
  archiveprefix = {arXiv},
  langid = {english}
}

@article{laflorencieTopologicalOrderRandom2022,
  title = {Topological Order in Random Interacting {{Ising-Majorana}} Chains Stabilized by Many-Body Localization},
  author = {Laflorencie, Nicolas and Lemari{\'e}, Gabriel and Mac{\'e}, Nicolas},
  year = {2022},
  month = jul,
  journal = {Phys. Rev. Research},
  volume = {4},
  number = {3},
  pages = {L032016},
  issn = {2643-1564},
  doi = {10.1103/PhysRevResearch.4.L032016},
  urldate = {2025-06-16},
  langid = {english}
}

@misc{laflorencieUniversalSignaturesMajorana2023,
  title = {Universal Signatures of {{Majorana}} Zero Modes in Critical {{Kitaev}} Chains},
  author = {Laflorencie, Nicolas},
  year = {2023},
  month = nov,
  number = {arXiv:2311.07571},
  eprint = {2311.07571},
  publisher = {arXiv},
  doi = {10.48550/arXiv.2311.07571},
  urldate = {2025-04-07},
  archiveprefix = {arXiv},
  langid = {english}
}

@article{monthusFinitesizeScalingProperties2004a,
  title = {Finite-Size Scaling Properties of Random Transverse-Field {{Ising}} Chains : {{Comparison}} between Canonical and Microcanonical Ensembles for the Disorder},
  shorttitle = {Finite-Size Scaling Properties of Random Transverse-Field {{Ising}} Chains},
  author = {Monthus, Cecile},
  year = {2004},
  month = feb,
  journal = {Phys. Rev. B},
  volume = {69},
  number = {5},
  issn = {1098-0121, 1550-235X},
  doi = {10.1103/PhysRevB.69.054431},
  urldate = {2025-04-22},
  archiveprefix = {arXiv},
  langid = {english}
}

@article{motrunichInfiniterandomnessQuantumIsing2000,
  title = {Infinite-Randomness Quantum {{Ising}} Critical Fixed Points},
  author = {Motrunich, Olexei and Mau, Siun-Chuon and Huse, David A. and Fisher, Daniel S.},
  year = {2000},
  month = jan,
  journal = {Phys. Rev. B},
  volume = {61},
  number = {2},
  issn = {0163-1829, 1095-3795},
  doi = {10.1103/PhysRevB.61.1160},
  urldate = {2025-04-16},
  archiveprefix = {arXiv},
  langid = {english}
}

@article{nandkishoreManyBodyLocalization2015,
  title = {Many Body Localization and Thermalization in Quantum Statistical Mechanics},
  author = {Nandkishore, Rahul and Huse, David A.},
  year = {2015},
  month = mar,
  journal = {Annual Review of Condensed Matter Physics},
  volume = {6},
  number = {1},
  pages = {15--38},
  issn = {1947-5454, 1947-5462},
  doi = {10.1146/annurev-conmatphys-031214-014726},
  urldate = {2025-06-07},
  archiveprefix = {arXiv},
  langid = {english}
}

@article{sierant_many-body_2025,
  title = {Many-Body Localization in the Age of Classical Computing},
  author = {Sierant, Piotr and Lewenstein, Maciej and Scardicchio, Antonello and Vidmar, Lev and Zakrzewski, Jakub},
  year = {2025},
  month = jan,
  journal = {Reports on Progress in Physics},
  volume = {88},
  number = {2},
  pages = {026502},
  publisher = {IOP Publishing},
  issn = {0034-4885},
  doi = {10.1088/1361-6633/ad9756},
  urldate = {2025-04-14}
}

@article{luitz_absence_2020,
  title = {Absence of slow particle transport in the many-body localized phase},
  author = {Luitz, David J. and Lev, Yevgeny Bar},
  journal = {Phys. Rev. B},
  volume = {102},
  issue = {10},
  pages = {100202(R)},
  numpages = {6},
  year = {2020},
  month = {Sep},
  publisher = {American Physical Society},
  doi = {10.1103/PhysRevB.102.100202},
  url = {https://link.aps.org/doi/10.1103/PhysRevB.102.100202}
}

@article{Serbyn_quench_PRB_2014,
  title = {Quantum quenches in the many-body localized phase},
  author = {Serbyn, Maksym and Papi\ifmmode \acute{c}\else \'{c}\fi{}, Z. and Abanin, D. A.},
  journal = {Phys. Rev. B},
  volume = {90},
  issue = {17},
  pages = {174302},
  numpages = {10},
  year = {2014},
  month = {Nov},
  publisher = {American Physical Society},
  doi = {10.1103/PhysRevB.90.174302},
  url = {https://link.aps.org/doi/10.1103/PhysRevB.90.174302}
}

@article{gornyi_interacting_2005,
  author =        {Gornyi, I. V. and Mirlin, A. D. and Polyakov, D. G.},
  journal =       {Phys. Rev. Lett.},
  month =         nov,
  number =        {20},
  pages =         {206603},
  title =         {{Interacting} {Electrons} in {Disordered} {Wires}:
                   {Anderson} {Localization} and {Low}-{T}
                   {Transport}},
  volume =        {95},
  year =          {2005},
  doi =           {10.1103/PhysRevLett.95.206603},
  url =           {http://link.aps.org/doi/10.1103/PhysRevLett.95.206603},
}

@article{basko_metalinsulator_2006,
  author =        {Basko, D. M. and Aleiner, I. L. and Altshuler, B. L.},
  journal =       {Annals of Physics},
  month =         may,
  number =        {5},
  pages =         {1126--1205},
  title =         {Metal-insulator transition in a weakly interacting
                   many-electron system with localized single-particle
                   states},
  volume =        {321},
  year =          {2006},
  doi =           {10.1016/j.aop.2005.11.014},
  issn =          {0003-4916},
  url =           {http://www.sciencedirect.com/science/article/pii/
                  S0003491605002630},
}

@article{abanin_many-body_2019,
	title = {Many-body localization, thermalization, and entanglement},
	volume = {91},
	shorttitle = {Colloquium},
	url = {https://link.aps.org/doi/10.1103/RevModPhys.91.021001},
	doi = {10.1103/RevModPhys.91.021001},
	number = {2},
	urldate = {2021-11-05},
	journal = {Rev. Mod. Phys.},
	author = {Abanin, Dmitry A. and Altman, Ehud and Bloch, Immanuel and Serbyn, Maksym},
	month = may,
	year = {2019},
	pages = {021001},
}

@article{alet_many-body_2018,
	series = {Quantum simulation / {Simulation} quantique},
	title = {{Many-body localization: {An} introduction and selected topics}},
	volume = {19},
	issn = {1631-0705},
	shorttitle = {Many-body localization},
	url = {https://www.sciencedirect.com/science/article/pii/S163107051830032X},
	doi = {10.1016/j.crhy.2018.03.003},
	number = {6},
	urldate = {2021-11-05},
	journal = {Comptes Rendus Physique},
	author = {Alet, Fabien and Laflorencie, Nicolas},
	month = sep,
	year = {2018},
	pages = {498--525},
}

@article{olundBoundaryStrongZero2023,
  title = {Boundary strong zero modes},
  author = {Olund, Christopher T. and Yao, Norman Y. and Kemp, Jack},
  journal = {Phys. Rev. B},
  volume = {111},
  issue = {20},
  pages = {L201114},
  numpages = {6},
  year = {2025},
  month = {May},
  publisher = {American Physical Society},
  doi = {10.1103/PhysRevB.111.L201114},
  url = {https://link.aps.org/doi/10.1103/PhysRevB.111.L201114}
}

@article{youngNumericalStudyRandom1996,
  title = {A {{Numerical Study}} of the {{Random Transverse-Field Ising Spin Chain}}},
  author = {Young, A. P. and Rieger, H.},
  year = {1996},
  month = apr,
  journal = {Phys. Rev. B},
  volume = {53},
  pages = {8486--8498},
  issn = {0163-1829, 1095-3795},
  doi = {10.1103/PhysRevB.53.8486},
  urldate = {2025-06-04},
  archiveprefix = {arXiv},
  langid = {english}
}

@article{Gergs2016,
  author = {Gergs, N.~M. and Fritz, L. and Schuricht, D.},
  title = {Topological order in the Kitaev/Majorana chain in the presence of disorder and interactions},
  journal = {Phys. Rev. B},
  volume = {93},
  pages = {075129},
  year = {2016},
  doi = {10.1103/PhysRevB.93.075129},
  url = {https://doi.org/10.1103/PhysRevB.93.075129}
}

@article{Motrunich2001PRB,
  author = {Motrunich, Olexei and Damle, Kedar and Huse, David A.},
  title = {Griffiths effects and quantum critical points in dirty superconductors without spin-rotation invariance: One-dimensional examples},
  journal = {Phys. Rev. B},
  volume = {63},
  pages = {224204},
  year = {2001},
  doi = {10.1103/PhysRevB.63.224204},
  url = {https://doi.org/10.1103/PhysRevB.63.224204}
}

@article{Monthus2018JPA,
  author = {Monthus, C{\'e}cile},
  title = {Many-body localization: Construction of the emergent local conserved operators via block real-space renormalization},
  journal = {Journal of Physics A: Mathematical and Theoretical},
  volume = {51},
  pages = {465301},
  year = {2018},
  doi = {10.1088/1751-8121/aae0f6},
  url = {https://doi.org/10.1088/1751-8121/aae0f6}
}

@misc{essler_strong_2025,
      title={Strong zero modes in integrable spin-S chains}, 
      author={Fabian H. L. Essler and Paul Fendley and Eric Vernier},
      year={2025},
      eprint={2512.07742},
      archivePrefix={arXiv},
      url={https://arxiv.org/abs/2512.07742}, 
}

@article{vernier_strong_2024,
  title = {Strong Zero Modes in Integrable Quantum Circuits},
  author = {Vernier, Eric and Yeh, Hsiu-Chung and Piroli, Lorenzo and Mitra, Aditi},
  journal = {Phys. Rev. Lett.},
  volume = {133},
  issue = {5},
  pages = {050606},
  numpages = {7},
  year = {2024},
  month = {Aug},
  doi = {10.1103/PhysRevLett.133.050606},
  url = {https://link.aps.org/doi/10.1103/PhysRevLett.133.050606}
}

@misc{moudgalya_strong_2026,
      title={Strong Zero Modes via Commutant Algebras}, 
      author={Sanjay Moudgalya and Olexei I. Motrunich},
      year={2026},
      eprint={2603.02326},
      archivePrefix={arXiv},
      url={https://arxiv.org/abs/2603.02326}
}

@article{mukherjee_emergent_2024,
  title = {Emergent strong zero mode through local Floquet engineering},
  author = {Mukherjee, Bhaskar and Melendrez, Ronald and Szyniszewski, Marcin and Changlani, Hitesh J. and Pal, Arijeet},
  journal = {Phys. Rev. B},
  volume = {109},
  issue = {6},
  pages = {064303},
  numpages = {23},
  year = {2024},
  month = {Feb},
  publisher = {American Physical Society},
  doi = {10.1103/PhysRevB.109.064303},
  url = {https://link.aps.org/doi/10.1103/PhysRevB.109.064303}
}

@article{ling_disorder_2024,
  title = {Disorder-induced topological phase transition in a driven Majorana chain},
  author = {Ling, Henry and Richard, Philip and Koshkaki, Saeed Rahmanian and Kolodrubetz, Michael and Meidan, Dganit and Mitra, Aditi and Pereg-Barnea, T.},
  journal = {Phys. Rev. B},
  volume = {109},
  issue = {15},
  pages = {155144},
  numpages = {10},
  year = {2024},
  month = {Apr},
  publisher = {American Physical Society},
  doi = {10.1103/PhysRevB.109.155144},
  url = {https://link.aps.org/doi/10.1103/PhysRevB.109.155144}
}

@misc{fortin_finite_2026,
      title={Finite and disordered Kitaev chains: a large deviation study}, 
      author={Clément Fortin and Kai Wang and Tami Pereg-Barnea},
      year={2026},
      eprint={2606.17881},
      archivePrefix={arXiv},
      url={https://arxiv.org/abs/2606.17881}
}

@misc{gehrmann2026exactstrongzeromodes,
      title={Exact strong zero modes are generic in integrable spin systems with large anisotropy}, 
      author={Sascha Gehrmann},
      year={2026},
      eprint={2605.26205},
      archivePrefix={arXiv},
      url={https://arxiv.org/abs/2605.26205}, 
}

@article{verresen2018topology,
  author    = {Verresen, Ruben and Jones, Nick G. and Pollmann, Frank},
  title     = {Topology and Edge Modes in Quantum Critical Chains},
  journal   = {Physical Review Letters},
  volume    = {120},
  number    = {5},
  pages     = {057001},
  year      = {2018},
  doi       = {10.1103/PhysRevLett.120.057001},
  eprint    = {1709.03508},
  archivePrefix = {arXiv}
}

@article{scaffidi2017gapless,
  author    = {Scaffidi, Thomas and Parker, Daniel E. and Vasseur, Romain},
  title     = {Gapless Symmetry-Protected Topological Order},
  journal   = {Physical Review X},
  volume    = {7},
  number    = {4},
  pages     = {041048},
  year      = {2017},
  doi       = {10.1103/PhysRevX.7.041048},
  eprint    = {1705.01557},
  archivePrefix = {arXiv}
}

@article{verresen2021gapless,
  author    = {Verresen, Ruben and Thorngren, Ryan and Jones, Nick G. and Pollmann, Frank},
  title     = {Gapless Topological Phases and Symmetry-Enriched Quantum Criticality},
  journal   = {Physical Review X},
  volume    = {11},
  number    = {4},
  pages     = {041059},
  year      = {2021},
  doi       = {10.1103/PhysRevX.11.041059},
  eprint    = {1905.06969},
  archivePrefix = {arXiv}
}

@article{Igloi_finite-size_2007,
  title = {Finite-size scaling of pseudocritical point distributions in the random transverse-field Ising chain},
  author = {Igl{\'o}i, Ferenc and Lin, Yu-Cheng and Rieger, Heiko and Monthus, C{\'e}cile},
  journal = {Phys. Rev. B},
  volume = {76},
  issue = {6},
  pages = {064421},
  numpages = {5},
  year = {2007},
  month = {Aug},
  publisher = {American Physical Society},
  doi = {10.1103/PhysRevB.76.064421},
  url = {https://link.aps.org/doi/10.1103/PhysRevB.76.064421}
}

@article{lutchyn2010,
  author  = {Lutchyn, Roman M. and Sau, Jay D. and Das Sarma, S.},
  title   = {Majorana Fermions and a Topological Phase Transition in Semiconductor-Superconductor Heterostructures},
  journal = {Physical Review Letters},
  volume  = {105},
  pages   = {077001},
  year    = {2010}
}

@article{oreg2010,
  author  = {Oreg, Yuval and Refael, Gil and {von Oppen}, Felix},
  title   = {Helical Liquids and Majorana Bound States in Quantum Wires},
  journal = {Physical Review Letters},
  volume  = {105},
  pages   = {177002},
  year    = {2010}
}

@article{sarma2015,
  author  = {Das Sarma, Sankar and Freedman, Michael and Nayak, Chetan},
  title   = {Majorana zero modes and topological quantum computation},
  journal = {npj Quantum Information},
  volume  = {1},
  pages   = {15001},
  year    = {2015}
}

@article{mi2022,
  author  = {Mi, X. and others},
  title   = {Noise-resilient edge modes on a chain of superconducting qubits},
  journal = {Science},
  volume  = {378},
  pages   = {785},
  year    = {2022}
}

@article{marra2022,
  author  = {Marra, P.},
  title   = {Majorana nanowires for topological quantum computation},
  journal = {Journal of Applied Physics},
  volume  = {132},
  pages   = {231101},
  year    = {2022}
}

@article{dvir2023,
  author  = {Dvir, T. and others},
  title   = {Realization of a minimal Kitaev chain in coupled quantum dots},
  journal = {Nature},
  volume  = {614},
  pages   = {445},
  year    = {2023}
}

@article{jin2025,
  author  = {Jin, Feitong and others},
  title   = {Topological prethermal strong zero modes on superconducting processors},
  journal = {Nature},
  volume  = {645},
  number  = {8081},
  pages   = {626--632},
  year    = {2025},
  doi     = {10.1038/s41586-025-09476-z}
}

@article{rachel2025,
  author  = {Rachel, Stephan and Wiesendanger, Roland},
  title   = {Majorana quasiparticles in atomic spin chains on superconductors},
  journal = {Physics Reports},
  volume  = {1099},
  pages   = {1--28},
  year    = {2025}
}

@misc{sotogarcia2025,
  author        = {Soto-Garcia, Jose and Chepiga, Natalia},
  title         = {Infinite randomness criticality and localization of the floating phase in arrays of {R}ydberg atoms trapped with non-perfect tweezers},
  year          = {2025},
  eprint        = {2506.11985},
  archivePrefix = {arXiv}
}

@misc{prodius2026,
  author        = {Prodius, M. and Aramthottil, A. S. and Zakrzewski, J.},
  title         = {Interplay of localization and topology in disordered dimerized array of {R}ydberg atoms},
  year          = {2026},
  eprint        = {2505.07720},
  archivePrefix = {arXiv}
}

@article{li2025,
  author  = {Li, X. and Zhou, S. and Chen, X. and Li, C. and Wang, H.},
  title   = {Random displacements in critical {R}ydberg atom arrays},
  journal = {Physical Review B},
  volume  = {112},
  pages   = {L180202},
  year    = {2025}
}

@misc{yue2025,
  author        = {Yue, Z. and Mao, Y.-F. and Liang, X. and Hua, Z.-X. and Ge, P. and Chao, Y.-X. and Li, K. and Jia, C. and Tey, M. K. and Xu, Y. and You, L.},
  title         = {Observation of average topological phase in disordered {R}ydberg atom array},
  year          = {2025},
  eprint        = {2505.06286},
  archivePrefix = {arXiv}
}

@article{brodoloni2025,
  author  = {Brodoloni, L. and Vovrosh, J. and Juli{\`a}-Farr{\'e}, S. and Dauphin, A. and Pilati, S.},
  title   = {Spin-glass quantum phase transition in amorphous arrays of {R}ydberg atoms},
  journal = {Physical Review A},
  volume  = {112},
  pages   = {L051303},
  year    = {2025}
}

@article{schmid2024,
  author  = {Schmid, H. and Penner, A.-G. and Yang, K. and Glazman, L. and {von Oppen}, F.},
  title   = {Robust spectral {$\pi$} pairing in the random-field {F}loquet quantum {I}sing model},
  journal = {Physical Review Letters},
  volume  = {132},
  pages   = {210401},
  year    = {2024}
}

@misc{mockel2026,
  author        = {M{\"o}ckel, F. and Schmid, H. and {von Oppen}, F.},
  title         = {Floquet product mode and eigenphase order},
  year          = {2026},
  eprint        = {2602.19795},
  archivePrefix = {arXiv}
}

@misc{faure2026,
  author        = {Faure, Quentin and Takayoshi, Shintaro and Simonet, Virginie and Grenier, B{\'e}atrice and Raymond, St{\'e}phane and Ressouche, Eric and Fabr{\`e}ges, Xavier and Lejay, Pascal and Giamarchi, Thierry and Petit, Sylvain},
  title         = {Non-magnetic impurities as a quantum microscope of finite size effects in spin chains},
  year          = {2026},
  eprint        = {2610.34596},
  archivePrefix = {arXiv}
}

@article{shi_quantum_2023,
  title = {Quantum Simulation of Topological Zero Modes on a 41-Qubit Superconducting Processor},
  author = {Shi, Yun-Hao and Liu, Yu and Zhang, Yu-Ran and Xiang, Zhongcheng and Huang, Kaixuan and Liu, Tao and Wang, Yong-Yi and Zhang, Jia-Chi and Deng, Cheng-Lin and Liang, Gui-Han and Mei, Zheng-Yang and Li, Hao and Li, Tian-Ming and Ma, Wei-Guo and Liu, Hao-Tian and Chen, Chi-Tong and Liu, Tong and Tian, Ye and Song, Xiaohui and Zhao, S. P. and Xu, Kai and Zheng, Dongning and Nori, Franco and Fan, Heng},
  journal = {Phys. Rev. Lett.},
  volume = {131},
  issue = {8},
  pages = {080401},
  numpages = {6},
  year = {2023},
  month = {Aug},
  publisher = {American Physical Society},
  doi = {10.1103/PhysRevLett.131.080401},
  url = {https://link.aps.org/doi/10.1103/PhysRevLett.131.080401}
}

@article{nandkishoreMarginalAnderson2014,
  title   = {Marginal {A}nderson localization and many-body delocalization},
  author  = {Nandkishore, Rahul and Potter, Andrew C.},
  journal = {Phys. Rev. B},
  volume  = {90},
  pages   = {195115},
  year    = {2014},
  doi     = {10.1103/PhysRevB.90.195115},
  eprint  = {1406.0847},
  archivePrefix = {arXiv}
}

@misc{moudgalyaPerturbative2020,
  title         = {Perturbative instability towards delocalization at phase
                   transitions between {MBL} phases},
  author        = {Moudgalya, Sanjay and Huse, David A. and Khemani, Vedika},
  year          = {2020},
  eprint        = {2008.09113},
  archivePrefix = {arXiv},
  primaryClass  = {cond-mat.dis-nn}
}

\section*{End Matter}

\noindent \textit{\textbf{SDRG for the Majorana chain.}}
The LEMs, the parity gap and the fractions of Table~\ref{table: sdrg_summary} all follow from the SDRG applied to the Majorana Hamiltonian \eqref{eq: majorana_hamiltonian}. Each iteration identifies the largest local coupling $\Omega = \max \{X_i, h_i\}$ between two Majorana fermions. The two Majoranas linked by $\Omega$ form the high-energy pair: we diagonalize it and project the Hamiltonian onto its low-energy subspace, retaining terms up to order $\Omega^{-1}$. Formulated with Majoranas, these RG rules hold not only for the ground state but for all excited states, which is the real-space renormalization group-X (RSRG-X)~\cite{Monthus_strong_majorana_2018}. Depending upon whether a field term $h_ja_jb_j$ or a bond term $X_jb_ja_{j+1}$ is decimated, the surviving Majoranas and couplings are
\begin{align}
    \label{eq:sdrg_step_h}
    \nonumber
    h_j = \Omega  \hspace{0.5cm} & a'_{j+1} = \frac{a_{j+1}+ \frac{X_j}{h_j}a_j}{\sqrt{1+(X_j/h_j)^2}} + \mathcal{O}\bigg(\frac{1}{\Omega^2}\bigg)\\
    & b'_{j-1} = \frac{b_{j-1}+ \frac{X_{j-1}}{h_j}b_j}{\sqrt{1+(X_{j-1}/h_j)^2}} + \mathcal{O}\bigg(\frac{1}{\Omega^2}\bigg)\\
    \nonumber
    & X'_{j-1} = \frac{X_{j-1}X_j}{h_j}
\end{align}
or
\begin{align}
    \label{eq:sdrg_step_X}
    \nonumber
    X_j = \Omega  \hspace{0.5cm} & a'_{j} = \frac{a_{j}+ \frac{h_j}{X_j}a_{j+1}}{\sqrt{1+(h_j/X_j)^2}} + \mathcal{O}\bigg(\frac{1}{\Omega^2}\bigg)\\
    & b'_{j+1} = \frac{b_{j+1}+ \frac{h_{j+1}}{X_j}b_j}{\sqrt{1+(h_{j+1}/X_j)^2}} + \mathcal{O}\bigg(\frac{1}{\Omega^2}\bigg)\\
    \nonumber
    &h'_{j} = \frac{h_j h_{j+1}}{X_j}
\end{align}
The elimination of a field term creates a new bond term and vice versa, so the form of Eq.~\eqref{eq: majorana_hamiltonian} is preserved, with one pair of Majoranas less at each step. Iterating until a single pair survives yields the lowest-energy mode; its wavefunction in terms of the original $2L$ Majoranas follows by iterating Eqs.~\eqref{eq:sdrg_step_h} and \eqref{eq:sdrg_step_X} backwards.

\begin{figure}
  \centering
  \includegraphics[width=1\columnwidth]{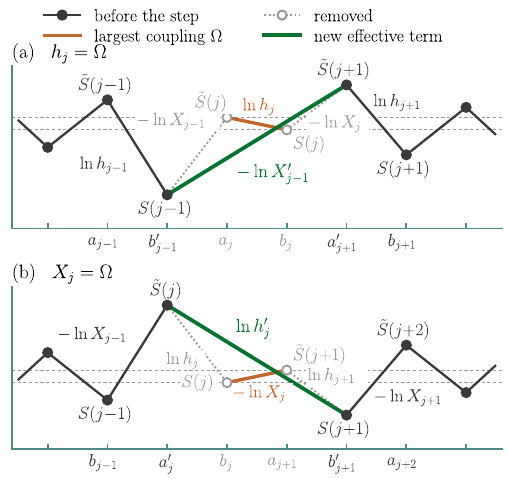}
  \caption{Illustration of how a single RG step changes the random walk sequence $\tilde{S}, S$. The largest coupling $\Omega$ corresponds in log variables to the smallest change in the sequence (shown in orange) with the dotted lines representing the difference from its neighboring points. (a) When $\Omega$ is a field $h_j$, the points $\tilde{S}(j)$ and $S(j)$ are deleted along with the dotted bonds joining them with the neighbours and replaced with a renormalized difference (shown in green). Note that the green line has an opposite slope to the orange one, showing the replacement a field variable by a bond variable. (b) same step when $\Omega=X_j$. The bond variable is now replaced with a renormalized field variable. The Majorana fermions corresponding to the points in the random walk sequence are shown on the x-axis.}
  \label{fig:walk_classes}
\end{figure}

\vskip 0.1cm
\noindent \textit{\textbf{Random-walk picture.}}
The random walks $S(j)$ and $\tilde{S}(j)$ make this procedure geometric. The ordered sequence $\tilde{S}(1),S(1), \tilde{S}(2), S(2),\dots, \tilde{S}(L), S(L)$ forms a zig-zag potential (see Fig.~\ref{fig:walk_classes}), since
\begin{align}
    \nonumber
    &S(j) - \tilde{S}(j) = \ln h_j < 0\\
    & \tilde{S}(j+1) - S(j)=-\ln X_j >0,
\end{align}
where we have assumed $0< h_j, X_j <1$ for all $j$ without loss of generality. The operators $a_j$ and $b_j$ thus sit at the peaks $\tilde{S}(j)$ and at the troughs $S(j)$ of this sequence, respectively.
In log variables, the largest coupling $\Omega$ is either the smallest dip between $\tilde{S}(j)$ and $S(j)$ (when $h_j=\Omega$) or the smallest rise between $S(j)$ and $\tilde{S}(j+1)$ (when $X_j=\Omega$). In the first case, Eq.~\eqref{eq:sdrg_step_h} removes $\tilde{S}(j)$ and $S(j)$ and directly connects $S(j-1)$ to $\tilde{S}(j+1)$ by the effective positive term $-\ln X'_{j-1}$. In the second case, $S(j)$ and $\tilde{S}(j+1)$ are removed and $\tilde{S}(j)$ and $S(j+1)$ are connected by the effective negative term $\ln h'_j$. In both cases, the surviving peaks (troughs) are higher (lower) than the eliminated ones. The last surviving pair is therefore $\tilde{S}(\ell^*)$ and $S(r^*)$, with $\ell^* < r^*$, such that $\tilde{S}(\ell^*)-S(r^*)\equiv G$ is the largest decline between any peak and any later trough, i.e. the maximal drawdown.
\vskip 0.1cm
\noindent \textit{\textbf{Lowest-energy Majoranas (LEM) and parity gap.}}
The lowest single-particle mode of Eq.~\eqref{eq: majorana_hamiltonian} is the complex fermion $\Phi_0=(\Gamma^0_l+i\Gamma^0_r)/2$, whose energy is the parity gap $\Delta_p$; its two Majorana components $\Gamma^0_{l,r}$ are the LEMs. Within SDRG, they are the last surviving pair of effective Majoranas, $\tilde{a}_{\ell^*}$ and $\tilde{b}_{r^*}$, in the limit $\Omega\to 0$. Their coupling gives the parity gap, $\ln\Delta_p\simeq -G$, which is Eq.~\eqref{eq: parity_gap_irfp}. Undoing the $L-1$ rotations of Eqs.~\eqref{eq:sdrg_step_h} and \eqref{eq:sdrg_step_X} expresses the LEMs in terms of the original Majoranas:
\begin{align}
    \label{eq: LEM_operators}
    \Gamma^0_{l} \simeq \frac{1}{\mathcal{N}_a}\sum_{j=1}^{r^*}e^{\tilde{S}(j)-\tilde{S}(\ell^*)}\,a_j ,
    \quad
    \Gamma^0_{r} \simeq \frac{1}{\mathcal{N}_b}\sum_{j=\ell^*}^{L} e^{-[S(j)-S(r^*)]}\,b_j ,
\end{align}
with normalization factors $\mathcal{N}_{a,b}$. Each LEM is thus peaked at one end of the maximal drawdown ($\Gamma^0_l$ at $\ell^*$, $\Gamma^0_r$ at $r^*$) and decays as the random walk moves away from that extremum. The SZMs of Eq.~\eqref{szm_ising} have the same structure, but are peaked at the global extrema $j_h$ and $j_v$. Their overlap, evaluated at the saddle point, gives the fidelities of Eq.~\eqref{eq: fidelity_maximal_drawdown}: $\mathcal{F}_l\simeq 1$ if $j_h=\ell^*$, and is suppressed by $e^{-[\tilde{S}(j_h)-\tilde{S}(\ell^*)]}$ otherwise, and similarly for $\mathcal{F}_r$. A long-lived bulk spin therefore requires the SZM and the LEM to sit on the same site.

\begin{figure}
  \centering
  \includegraphics[width=1\columnwidth]{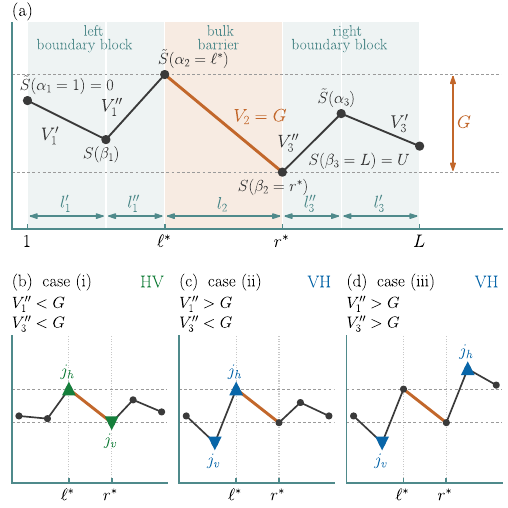}
  \caption{(a) Illustration of the bulk and the boundary blocks of the renormalized random walk sequence $\tilde{S}, S$. Each boundary block (shaded green region) has one excursion. The lengths over which the excursions occur are $l_1', l_1''$ for the left boundary block and $l_3',l_3''$ for the right boundary block. The maximal drawdown occurs in the bulk with a magnitude $V_2=G$. Depending on the magnitudes of $V_1''$ and $V_3''$, $j_h$ and $j_v$ either are the same as $\ell^*$ and $r^*$, or different from them, giving rise to three cases: (b) HV scenario (c) VH scenario with $j_h=\ell^*$ but $j_v\neq r^*$ and (d) rare VH scenario with $j_h\neq \ell^*$ and $j_v\neq r^*$.}
  \label{fig:sdrg_blocks}
\end{figure}

\vskip 0.1cm
\noindent \textit{\textbf{Fractions of HV and VH samples.}}
To compute the probabilities of the different fidelity sectors, we follow the finite-chain SDRG construction of Fisher and Young~\cite{young_distributions_1998} and divide the chain into a left boundary block, a bulk barrier and a right boundary block, the bulk barrier being the maximal drawdown $G$. Immediately before the final RG decimation, only the two sites $\ell^*$ and $r^*$ survive, while the two boundary blocks constitute the already decimated regions of the chain. We refine each boundary block by including one excursion in it, see Fig.~\ref{fig:sdrg_blocks}. This refined landscape involves six renormalized characteristic sites in the alternating sequence $\tilde{S}(\alpha_i)$, $S(\beta_i)$ with $i=1,2,3$, such that $\alpha_1=1$, $\alpha_2=\ell^*$, $\beta_2=r^*$ and $\beta_3=L$. The joint density of the boundary blocks and of the bulk barrier in the microcanonical ensemble is then
\begin{align}
\mathcal{M}^{\rm micro}(U,L) ={}& G^2\,\mathcal{E}^{(1)}_G\,P_G(G,l_2)\,\mathcal{E}^{(3)}_G \nonumber\\
&\times\delta\big(L-l_1'-l_1''-l_2-l_3'-l_3''\big) \nonumber\\
&\times\delta\big(U+V_1'-V_1''+G-V_3''+V_3'\big),
\end{align}
where $U=S(L)$ and $\mathcal{E}^{(i)}_G\equiv\mathcal{E}_G(V_i',l_i';V_i'',l_i'')$, with $i=1$ ($i=3$) for the left (right) boundary block. $P_G$ and $\mathcal{E}_G$ are the probability densities of the bulk barrier and of the boundary blocks, respectively, and the last delta function is the microcanonical constraint. This construction allows for three possibilities (see Fig.~\ref{fig:sdrg_blocks}):
\\
(i) $[V_1''< G]$ and $[V_3'' < G]$: neither the minimum $S(\beta_1)$ can be lower than $S(r^*)$ nor the maximum $\tilde{S}(\alpha_3)$ can be higher than $\tilde{S}(\ell^*)$, so that $j_h = \ell^* = l_1'+l_1''$ and $j_v = r^* = l_1'+l_1''+l_2$. This is the HV class, with $\mathcal{F}_l=\mathcal{F}_r=1$.\\
(ii) $[V_1''> G]$ and $[V_3'' < G]$, or $[V_1''< G]$ and $[V_3'' > G]$: the valley $j_v$ occurs before the hill $j_h$. In the first case, $j_v=l_1'\neq r^*$ whereas $j_h=l_1'+l_1''= \ell^*$; in the second case, $j_v = l_1'+l_1''+l_2 = r^*$ but $j_h = j_v + l_3''\neq \ell^*$. Both give a VH sample with one long-lived spin.\\
(iii) $[V_1''> G]$ and $[V_3'' > G]$: $j_v =l_1'\neq r^*$ and $j_h = j_v +l_1''+ l_2 + l_3'' \neq \ell^*$, resulting in $\mathcal{F}_{l,r}=0$ and no long-lived spin.

The probability of each case follows by integrating the measure over the potentials and the lengths of the segments with the corresponding constraints. These calculations, which lead to the exact results of Table~\ref{table: sdrg_summary}, are given in detail in the Supplementary Material.

\vskip 0.1cm
\noindent \textit{\textbf{Ensemble dependence.}}
Although we have enforced microcanonical criticality, i.e. $\delta=0$ in each sample, the mechanism is unchanged with canonical criticality, where $\delta$ vanishes only on average and fluctuates by $\mathcal{O}(1/\sqrt{L})$ from sample to sample. The same SDRG procedure gives asymptotically exact fractions in both ensembles, see Table~\ref{table: sdrg_summary}. The HV fraction remains $1/2$, while the fluctuations of $\delta$ shift weight within the VH class from samples with one long-lived spin to samples with none, whose fraction rises from $1.2\%$ to $11.4\%$.

\clearpage
\onecolumngrid
\section{Supplementary material}

\subsection{Details of SDRG calculations}

As explained in the main text and in the end matter, the joint distribution of the two fidelities can be obtained from the joint distribution of the four positions $(j_h,j_v,\ell^*,r^*)$ in a disordered sample of length $L$. At criticality for large $L$, one can work in the Brownian scaling limit, where the discrete random walk made of the alternating sequence of $S(.)$ and ${\tilde S}(.)$ become a single Brownian trajectory $U(0 \leq x \leq L)$ of length $L$ starting at $U(x=0)=0$ and ending at $U(x=L)=U$, where the microcanonical ensemble corresponds to the special case $U=0$ (Brownian bridge), while the canonical ensemble corresponds to the integration over the final position with the Gaussian measure $ \frac{e^{- \frac{ U^2}{4L}}} {\sqrt{4\pi L}} $ (Free Brownian). Known results concern the joint distribution of the following pairs of positions:

(i) the joint probability distribution of the position $j_h$ of the maximum $U_{max}$ 
and of the position $j_v$ of the minimum $U_{min}$ 
\begin{align}
 & U(j_h) \equiv  \max_{0 \leq x \leq L} U(x) =  U_{max}    \\
    & U(j_v) \equiv \min_{0 \leq x \leq L} U(x) = U_{min} 
    \label{eq: max_min_brownian}
\end{align}
is known via probabilistic methods (see \cite{mori_distribution_2020}
with Eqs 35,37,39 for the canonical ensemble and Eqs 82,95 for the microcanonical ensemble).

(ii) the joint probability distribution of the end-positions $(\ell^*,r^*)$ of the maximal drawdown $G$
\begin{align}
 & U(\ell^*) - U(r^*) \equiv  \max_{0 \leq x < y \leq L} \bigg( U(x) - U(y) \bigg) = G
    \label{eq: maxdrawdown_brownian}
\end{align}
can be obtained from the finite-size-SDRG, as recalled in the next subsection.

\subsubsection{Reminder on the joint distribution of the log-gap $G $ (maximal drawdown) and of
its end-positions $(\ell^*,r^*)$  }

At criticality in the thermodynamic limit $L \to + \infty$, the SDRG at RG scale $\Gamma$ only involves 
the joint probability distribution $P_\Gamma(V,l)$ of the potential difference $V \in [\Gamma,+\infty[$
and of the length $l \in ]0,+\infty[$ of a single renormalized bond, with the following explicit expression in Laplace transform with respect to $l$ 
\begin{align}
    \hat{P}_{\Gamma}^{[p]}(V) \equiv\int_{0}^{\infty}dl e^{-pl}P_{\Gamma}(V,l)
 = \frac{\sqrt{p}}{\sinh (\Gamma\sqrt{p})}e^{-(V-\Gamma)\sqrt{p}\coth (\Gamma\sqrt{p})}
    \label{eq: bulk_block_laplace_sol}
\end{align}

The analysis of the SDRG in systems of finite length $L$ \cite{young_distributions_1998,ledoussal_random_1999,Le_Doussal_exact_2003,monthusFinitesizeScalingProperties2004a,Schehr_extreme_2010} requires to take into account also the two boundary blocks associated to the two boundary conditions. For the present model of the RTFIC with free-spin-boundary-conditions,
the appropriate joint probability distribution $E_{\Gamma}(V,l)$ 
of the potential difference $V \in [0,+\infty[$
and of the length $l \in ]0,+\infty[$ of the boundary block
has for Laplace transform w.r.t.the length $l$
\begin{eqnarray}
{\hat E}^{[p]}_{\Gamma}(V)  \equiv \int_0^{+\infty} dl e^{-p l} E_{\Gamma} ( V, l)
  =\frac{ 1 }{\Gamma}   e^{ - V  \sqrt{p} \coth (\Gamma \sqrt{p} ) } 
\label{LaplaceDEADsolution}
\end{eqnarray}
while the integration over $V \in [0,+\infty[$ yields the Laplace transform ${\hat E}^{[p]}_{\Gamma} $ of the probability distribution $E_{\Gamma}(l) $ of 
the length $l$ alone 
\begin{eqnarray}
{\hat E}^{[p]}_{\Gamma} \equiv \int_0^{+\infty} dl e^{-p l} E_{\Gamma} (  l)
 =\int_{0}^{+\infty} dV {\hat E}^{[p]}_{\Gamma}(V)  = 
 \frac{1}{ \Gamma \sqrt{p} \coth (\Gamma \sqrt{p} ) } 
= \frac{ \tanh (\Gamma \sqrt{p} )  }{\Gamma \sqrt{p} }
\label{Laplaceboundarysolution}
\end{eqnarray}

The main result is that the SDRG-measure in finite-size 
can be written in a quasi-factorized form for any RG-scale $\Gamma$
in terms of the bulks blocks $P_\Gamma(.,.) $ and boundary blocks $E_{\Gamma}(.,.) $
\cite{young_distributions_1998,ledoussal_random_1999,Le_Doussal_exact_2003,monthusFinitesizeScalingProperties2004a,Schehr_extreme_2010}. 
In particular at criticality in the canonical ensemble \cite{young_distributions_1998}, 
the measure associated to the last decimation 
at scale $G$ involves the corresponding bulk bond $P_{G}(V_2=G,l_2) $
being decimated
surrounded by the two boundary blocks $E_{G}(V_1,l_1) $ and $ E_{G}(V_3,l_3)$ 
\begin{eqnarray}
{\cal P}^{cano}_L( V_1,l_1; V_2=G,l_2;V_3,l_3) 
&& = G^2  E_{G}(V_1,l_1)  P_{G}(G,l_2)   E_{G}(V_3,l_3)
 \delta(l_1+l_2+l_3-L)
\label{LastDecimCano}
\end{eqnarray}
where the only factor preventing the full factorization is the delta function $\delta(l_1+l_2+l_3-L) $
imposing that the sum of the lengths of the three renormalized bonds should reproduce the system length $L$. This measure of Eq. \ref{LastDecimCano} is useful to obtain the probability distributions
of the log-gap $G$ and of the end-to-end correlations in chains of size $L$ as discussed in detail in 
\cite{young_distributions_1998}, as well as any other observable determined by the final decimation. Here we are interested into 
 the joint distribution
of the log-gap $G $ and of
its end-positions $(\ell^*,r^*)$ that can be obtained from Eq. \ref{LastDecimCano} 
via integration over the variables $(V_1,V_3,l_1,l_2,l_3)$ after imposing the definitions $\ell^*=l_1 $ and $r^*=l_1+l_2 $
via delta functions 
\begin{eqnarray}
P^{cano}_L( G; \ell^*,r^*) 
&& =\int_0^{+\infty} dV_1 \int_0^{+\infty} dV_3 \int_0^{+\infty} dl_1 \int_0^{+\infty} dl_2 \int_0^{+\infty} dl_3 {\cal P}^{cano}_L( V_1,l_1; V_2=G,l_2;V_3,l_3) 
\delta(l_1-\ell^*) \delta(l_2-(r^*-\ell^*) ) 
\nonumber \\
&& =G^2  E_{G}(\ell^*) 
 P_{G}(G,r^*-\ell^*)   E_{G}(L-r^*)
\label{joint3}
\end{eqnarray}
In order to use the explicit Laplace transforms of Eqs \ref{eq: bulk_block_laplace_sol} and \ref{Laplaceboundarysolution}, it is convenient to characterize the distribution $P^{cano}_L( G; \ell^*,r^*) $ via the Laplace transform w.r.t. the three lengths $(\ell^*,r^*-\ell^*,L- r^*)$
\begin{eqnarray}
\int_0^{+\infty} d\ell^* e^{- p_1 \ell^*} \int_{\ell^*}^{+\infty} d r^* e^{- p_2 (r^*-\ell^*)} 
\int_{r^*}^{+\infty} dL e^{- p_3 (L-r^*)}
&& P^{cano}_L( G; \ell^*,r^*) 
 = 
 G^2  {\hat E}^{[p_1]}_{G}  
 \hat{P}_{G}^{[p_2]}(G)   {\hat E}^{[p_3]}_{G}
 \nonumber \\
 && = 
  \frac{ \tanh (G \sqrt{p_1} )  }{ \sqrt{p_1} }
 \times \frac{\sqrt{p_2}}{\sinh (G\sqrt{p_2})}
 \times  \frac{ \tanh (G \sqrt{p_3} )  }{ \sqrt{p_3} }
\label{joint3Laplace}
\end{eqnarray}
The special case where the Laplace variables coincide $p_1=p_2=p_3=s$  
\begin{eqnarray}
\int_0^{+\infty} d\ell^*  \int_{\ell^*}^{+\infty} d r^*  
\int_{r^*}^{+\infty} dL e^{- s L}
 P^{cano}_L( G; \ell^*,r^*) 
 = 
  \frac{ \tanh^2 (G \sqrt{s} )  }{ \sqrt{s} \sinh (G\sqrt{s})}
  =  \frac{\sinh (G\sqrt{s})    }{ \sqrt{s} \cosh^2 (G \sqrt{s} )}
\label{joint3Laplacecoinciding}
\end{eqnarray}
reproduces the Laplace transform w.r.t the size $L$ of the probability distribution of the log-gap $G$ alone \cite{young_distributions_1998,monthusFinitesizeScalingProperties2004a}.

In the microcanonical ensemble where the end-point $U(L)=U$ is fixed, 
one needs to impose the additional constraint $V_1-G+V_3=U$ via a delta function
with respect to the canonical case of Eq. \ref{LastDecimCano}
to obtain
the measure
\cite{monthusFinitesizeScalingProperties2004a,Schehr_extreme_2010}
\begin{eqnarray}
{\cal M}^{micro[U]}_L( V_1,l_1; V_2=G,l_2;V_3,l_3) 
&& = G^2  E_{G}(V_1,l_1)  P_{G}(G,l_2)   E_{G}(V_3,l_3)
 \delta(l_1+l_2+l_3-L) \delta(V_1-G+V_3-U) \ \ \ \ 
\label{LastDecimMicro}
\end{eqnarray}
where the normalization over all the variables $(V_1,l_1; V_2=G,l_2;V_3,l_3)$
corresponds to the Gaussian measure $ \frac{e^{- \frac{ U^2}{4L}}} {\sqrt{4\pi L}} $ of the end-potential $U$
\begin{eqnarray}
\int_0^{+\infty} dG \int_0^{+\infty} dV_1 \int_0^{+\infty} dV_3 \int_0^{+\infty} dl_1 \int_0^{+\infty} dl_2 \int_0^{+\infty} dl_3 
{\cal M}^{micro[U]}_L( V_1,l_1; V_2=G,l_2;V_3,l_3) 
&& = \frac{e^{- \frac{ U^2}{4L}}} {\sqrt{4\pi L}} 
\label{LastDecimMicroNorma}
\end{eqnarray}
So even if the normalization is explicitly known, it is simpler to do all calculations with the unnormalized measure ${\cal M}^{micro[U]}_L(.) $ that has simpler properties from the point of view of Laplace transforms. 
For instance in the microcanonical ensemble, the counterpart of Eq. \eqref{joint3}
is the measure associated to
 the log-gap $G $ and 
its end-positions $(\ell^*,r^*)$
\begin{eqnarray}
{\cal M}^{micro[U]}_L( G; \ell^*,r^*) 
&& = \int_0^{+\infty} dV_1 \int_0^{+\infty} dV_3 \int_0^{+\infty} dl_1 \int_0^{+\infty} dl_2 \int_0^{+\infty} dl_3 
{\cal M}^{micro[U]}_L( V_1,l_1; V_2=G,l_2;V_3,l_3)
\nonumber \\
&& \times \delta(l_1-\ell^*) \delta(l_2-(r^*-\ell^*) )
\nonumber \\
&& =G^2  \int_0^{U+G} dV_1 E_{G}(V_1,\ell^*)  P_{G}(G,r^*-\ell^*)   E_{G}(U+G-V_1,L-r^*)
\label{joint3micro}
\end{eqnarray}
In order to use the explicit Laplace transforms of Eqs \ref{LaplaceDEADsolution} and \ref{Laplaceboundarysolution}, it is convenient to characterize this measure via the Laplace transform w.r.t. the three lengths $(\ell^*,r^*-\ell^*,L- r^*)$
\begin{eqnarray}
&& \int_0^{+\infty} d\ell^* e^{- p_1 \ell^*} \int_{\ell^*}^{+\infty} d r^* e^{- p_2 (r^*-\ell^*)} 
\int_{r^*}^{+\infty} dL e^{- p_3 (L-r^*)}
 {\cal M}^{micro[U]}_L( G; \ell^*,r^*)  
 \nonumber \\
 && = 
 G^2 \theta(U+G)  \int_0^{U+G} dV_1 {\hat E}^{[p_1]}_{G}  (V_1)
 \hat{P}_{G}^{[p_2]}(G)   {\hat E}^{[p_3]}_{G}(U+G-V_1)
 \nonumber \\
 && = \theta(U+G)
\int_0^{U+G} dV_1
 e^{ - V_1  \sqrt{p_1} \coth (G \sqrt{p_1} ) } 
 \times \frac{\sqrt{p_2}}{\sinh (G\sqrt{p_2})}
 \times   e^{ - (U+G-V_1)  \sqrt{p_3} \coth (G \sqrt{p_3} ) } 
\label{joint3microLaplace}
\end{eqnarray}
The special case where the Laplace variables coincide $p_1=p_2=p_3=s$  
\begin{eqnarray}
&& \int_0^{+\infty} d\ell^*  \int_{\ell^*}^{+\infty} d r^* 
\int_{r^*}^{+\infty} dL e^{- s L}
 {\cal M}^{micro[U]}_L( G; \ell^*,r^*)  
  = 
\theta(U+G) \frac{\sqrt{s} (U+G)}{\sinh (G\sqrt{s})}
    e^{ - (U+G)  \sqrt{s} \coth (G \sqrt{s} ) } 
\label{joint3microLaplacecoinciding}
\end{eqnarray}
reproduces for $U=0$ the Laplace transform w.r.t. the size $L$ of the probability distribution of the
the log-gap $G$ alone at criticality in the microcanonical ensemble \cite{monthusFinitesizeScalingProperties2004a}.


\subsubsection{Refinement of the boundary block $E_{\Gamma}(V_1,l_1) $ to take into account the value and the position of its internal minimum  }

\begin{figure}
  \centering
  \includegraphics[width=0.8\columnwidth]{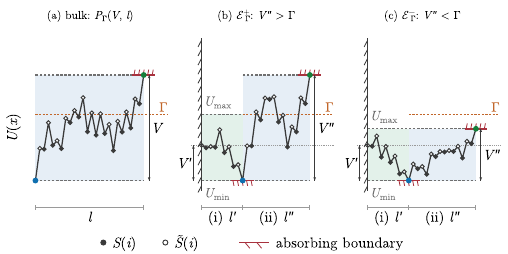}
  \caption{(a) Bulk block. (b,c) Boundary block with one excursion showing the two possibilities $V''>\Gamma$ and $V''<\Gamma$. }
  \label{fig:block_walks}
\end{figure}

As explained in the End Matter and illustrated on Fig.~\ref{fig:sdrg_blocks}, in order to be able to locate the position $j_v$ of the absolute minimum $U_{min}$ and the position $j_h$ of the absolute maximum $U_{max}$
in a sample characterized by the maximal drawdown $G$ with its end-points $(\ell^*,r^*)$
analyzed via the finite-size-SDRG in the previous subsection, one needs to refine the 
description of the two boundary blocks as follows :

(i) inside the left boundary block $E_{\Gamma} (V_1,l_1)$ rising from $U(0)=0$ to $U(l_1)=U(\ell^*)=V_1$,
one should keep the information on the value $(-V_1')$ and on the position $l_1'$ of its internal minimum
\begin{eqnarray}
-V_1' = \min_{0 \leq x \leq l_1} U(x) = U(l_1')
\label{ErefinementUmin}
\end{eqnarray}

(ii) inside the right boundary block $E_{\Gamma} (V_3,l_3)$ rising from $U(L-l_3)=U(r^*)=U(L)-V_3$ to $U(L)$, one should keep the information on the value and the position 
of its internal maximum $U(L-l_3')=U(L)+V_3'$.
Since this case can be obtained from the case (i),
we will now focus on the detailed analysis of the case (i).

To keep track of its internal minimum of Eq. \ref{ErefinementUmin},
the joint distribution $E_{\Gamma} (V_1,l_1) $ of Eq. \ref{LaplaceDEADsolution}
is now decomposed  as
\begin{eqnarray}
E_{\Gamma}(V_1,l_1) = \int_0^{\Gamma} dV_1'  \int_{V_1'}^{+\infty} dV_1'' \int_0^{+\infty} dl_1'  \int_0^{+\infty} dl_1''
{\cal E}_{\Gamma} ( V_1', l_1' ; V_1'', l_1'') \delta( V_1-(V_1''-V_1'))
 \delta(l_1-(l_1'+l_1'') )
\label{Erefinement}
\end{eqnarray}
into the refined joint distribution ${\cal E}_{\Gamma} ( V_1', l_1' ; V_1'', l_1'')$.
To compute its Laplace transform with respect to the two lengths $l_1'$ and $l_1''$ 
 \begin{eqnarray}
{\hat {\cal E}}^{[p_1',p_1'']}_{\Gamma} ( V_1' ; V_1'')  \equiv \int_0^{+\infty} dl_1' e^{-p_1' l_1'}  
\int_0^{+\infty} dl_1'' e^{-p_1'' l_1''} 
{\cal E}_{\Gamma} ( V_1', l_1' ; V_1'', l_1'')
\label{LaplaceDeadrefinement}
\end{eqnarray}
one needs to take into account all the conditions 
that the Brownian trajectory should satisfy on the two intervals $[0,l_1']$ and $[l'_1,l_1'+l_1'']$ as follows:

1)  During the interval $[0,l_1']$, while going from the initial condition $U(x=0)=0$ to the minimum $U_{min}=U(l_1')=-V_1' <0$ reached at $l_1'$,
the Brownian motion $U(x)$ should remain below the value $V_1=-V_1'+V_1'' >0$ 
(since $V_1$ should be reached for the first time only later at $l_1=l_1'+l_1''$),
as well as below $(-V_1'+\Gamma)>0$ in order to avoid any drawdown bigger than $\Gamma$. 
Putting all these conditions together, one needs to consider a Brownian motion
 starting at $U=0$ in the strip $ U \in ]U_{min}',U_{max}'[ $
 with absorbing boundaries at $U_{min}'=-V_1'$ and at
$U_{max}'=\min(-V_1'+V_1'', -V_1'+\Gamma)= min(V_1'', \Gamma) -V_1' >0$
 that should be absorbed at the boundary $U_{min}'$ at time $l_1'$ :
the Laplace transform associated to this first-passage problem at time $l_1'$ reads  (see \cite{Redner_first_passage_2023} for recent lecture notes on first-passage properties and \cite{Le_Doussal_exact_2003} for the analysis of extrema within the SDRG approach)
\begin{eqnarray}
 \theta(0<V_1'<\Gamma) \theta(V_1'<V_1'') \frac{ \sinh( \sqrt{p_1'} U_{max}')}{ \sinh( \sqrt{p_1'} (U_{max}'-U_{min}'))}
&&
= \theta(0<V_1'<\Gamma)\theta(V_1'<V_1'') \frac{ \sinh( \sqrt{p_1'} [\min(V_1'', \Gamma) -V_1'])}
{ \sinh( \sqrt{p_1'} \min(V_1'', \Gamma))}
\nonumber \\
&& 
= \begin{cases}
 \frac{ \sinh( \sqrt{p_1'} [ \Gamma -V_1'])}
{ \sinh( \sqrt{p_1'}  \Gamma)} \ \ \text{ if } \ \ 0<V_1'< \Gamma<V_1''
\\
 \frac{ \sinh( \sqrt{p_1'} [V_1'' -V_1'])}
{ \sinh( \sqrt{p_1'} V_1'')} \ \ \text{ if } \ \ 0<V_1' < V_1'' < \Gamma 
\end{cases}
\label{FirstPartUmin}
\end{eqnarray}

2) During the interval $[l'_1,l_1'+l_1'']$, the Brownian motion starting at the minimum $U_{min}=U(l_1')=-V_1' <0$  should reach the maximum $V_1=-V_1'+V_1''>0$ at $l_1=(l_1'+l_1'')$ 
without any drawdown bigger than $\Gamma$,
so one needs to distinguish two cases:

(2-a) if $V_1'' > \Gamma$, the problem is completely equivalent to the bulk probability $P_{\Gamma}(V_1'',l_1'')$
with the explicit Laplace transform of Eq. \ref{eq: bulk_block_laplace_sol}
\begin{eqnarray}
{\hat P}^{[p_1'']}_{\Gamma}(V_1'')  = \frac{ \sqrt{p_1''}   }{ \sinh(  \sqrt{p_1''} \Gamma) }  
e^{ - (V_1''-\Gamma)  \sqrt{p_1''} \coth (\Gamma \sqrt{p_1''} ) } \ \ \text{ for } \ \ V_1'' \in ]\Gamma,+\infty[
\label{SecondPartUminBIG}
\end{eqnarray}

(2-b) if $V_1'<V_1''<\Gamma$, then the drawdowns bigger than $\Gamma$ are not possible
so one just needs to consider
a Brownian motion starting at its minimum $U_{min}=-V_1'$ conditioned to reach the maximum $V_1=-V_1'+V_1''>0$ at $(l_1'+l_1'')$, with the corresponding Laplace transform with respect to $l_1''$ 
\begin{eqnarray}
 \frac{ \sqrt{p_1''}   }{ \sinh( \sqrt{p_1''} V_1'' ) }  \ \ \text{ for } \ \ V_1'<V_1'' <\Gamma
\label{SecondPartUminSMALL}
\end{eqnarray}

Putting Eqs. \ref{FirstPartUmin}
\ref{SecondPartUminBIG}
\ref{SecondPartUminSMALL} 
 together, one obtains that the double Laplace transform 
introduced in Eq. \ref{LaplaceDeadrefinement}
has two different expressions ${\hat {\cal E}}^{[p_1',p_1'']\pm}_{\Gamma} ( V_1' ; V_1'') $ 
\begin{equation}
\hat{\mathcal E}_{\Gamma}^{[p_1',p_1'']}(V_1';V_1'')
=
\begin{cases}
    \hat{\mathcal E}_{\Gamma}^{[p_1',p_1'']+}(V_1';V_1''),
    & 0<V_1'<\Gamma<V_1'', \\[6pt]
    \hat{\mathcal E}_{\Gamma}^{[p_1',p_1'']-}(V_1';V_1''),
    & 0<V_1'<V_1''<\Gamma,
\end{cases}
\label{ErefinementSolu}
\end{equation}
in the two sectors $0<V_1'< \Gamma<V_1'' $ 
and $0<V_1' < V_1'' < \Gamma $ respectively
with the following explicit expressions
\begin{equation}
\begin{aligned}
\hat{\mathcal E}_{\Gamma}^{[p_1',p_1'']+}(V_1';V_1'')
&=
\frac{1}{\Gamma}\times
\frac{\sinh(\sqrt{p_1'}(\Gamma-V_1'))}
     {\sinh(\sqrt{p_1'}\Gamma)}
\times \frac{\sqrt{p_1''}}{\sinh(\sqrt{p_1''}\Gamma)}
e^{-(V_1''-\Gamma)\sqrt{p_1''}\coth(\Gamma\sqrt{p_1''})},
\\[10pt]
\hat{\mathcal E}_{\Gamma}^{[p_1',p_1'']-}(V_1';V_1'')
&=
\frac{1}{\Gamma}\times
\frac{\sinh(\sqrt{p_1'}(V_1''-V_1'))}
  {\sinh(\sqrt{p_1'}V_1'')}
\times \frac{\sqrt{p_1''}}{\sinh(\sqrt{p_1''}V_1'')}.
\end{aligned}
\label{ErefinementSoluSectors}
\end{equation}

In both sectors, we will need the joint distributions ${\cal E}^{\pm}_{\Gamma} ( l_1' ; l_1'')  $ of the two lengths 
after integrating over the possible $(V_1',V_1'')$, with their Laplace transforms
\begin{equation}
\begin{aligned}
{\hat {\cal E}}^{[p_1',p_1'']+}_{\Gamma} && 
= \int_0^{\Gamma} dV_1' \int_{\Gamma}^{+\infty} dV_1''
\hat{\mathcal E}_{\Gamma}^{[p_1',p_1'']+}(V_1';V_1'')
&=  \frac{   \tanh \left( \frac{\sqrt{p_1'} \Gamma }{2} \right) } { \Gamma \sqrt{p_1'}  \cosh( \Gamma \sqrt{p_1''} )   }
\\[10pt]
{\hat E}^{[p_1',p_1'']-}_{\Gamma} && 
= \int_0^{\Gamma} dV_1''\int_0^{V_1''} dV_1'
\hat{\mathcal E}_{\Gamma}^{[p_1',p_1'']-}(V_1';V_1'')
&=\int_0^{\Gamma} dV_1''
  \frac{ \sqrt{p_1''} \tanh \left( \frac{\sqrt{p_1'} V_1''}{2} \right)  }{\Gamma \sqrt{p_1'}\sinh( \sqrt{p_1''} V_1'' ) }
\end{aligned}
\label{ErefinementSoluSectorsIntegpp}
\end{equation}
We will also need the special case of coinciding Laplace variables $p_1'=p_1''=p_1$ that represent the Laplace transforms ${\hat E}^{[p_1]\pm}_{\Gamma} $ of the probability distributions 
$E^{\pm}_{\Gamma}(l_1) $ of the total length $l_1=l_1'+l_1''$ in each sector $(\pm)$
\begin{equation}
\begin{aligned}
{\hat E}^{[p_1]+}_{\Gamma} && \equiv \int_0^{+\infty} dl_1 e^{-p_1l_1}  E^{+}_{\Gamma}(l_1)
&=  \frac{   \tanh \left( \frac{\sqrt{p_1} \Gamma }{2} \right) } { \Gamma \sqrt{p_1}  \cosh( \Gamma \sqrt{p_1} )   }
\\[10pt]
{\hat E}^{[p_1]-}_{\Gamma} && \equiv \int_0^{+\infty} dl_1 e^{-p_1 l_1}  E^{-}_{\Gamma}(l_1)
&=
 \frac{   \tanh \left( \frac{\sqrt{p_1} \Gamma }{2} \right) } {\Gamma\sqrt{p_1}}
\end{aligned}
\label{ErefinementSoluSectorsInteg}
\end{equation}

\subsubsection{ Joint Probabilities of the two fidelities in the Canonical ensemble}

In the canonical ensemble, the joint probability that generalises Eq. \ref{LastDecimCano}
 reads
\begin{align}
    \label{eq: sdrg_block_dist_canonical}
    {\cal P}^{cano}_L(V_1',l_1';V_1'',l_1'';V_2=G,l_2;V_3',l_3';V_3'',l_3'' ) 
    & = {G}^2 \mathcal{E}_{G}(V_1',l_1';V_1'',l_1'') P_{G}(G,l_2) \mathcal{E}_{G}(V_3',l_3';V_3'',l_3'')
    \nonumber \\
    & \times\delta(l_1'+l_1''+l_2+l_3'+l_3'' -L)
\end{align}
where the right boundary block $\mathcal{E}_{G}(V_3',l_3';V_3'',l_3'') $ 
has the same functional form as the left boundary block
with the following interpretation (see Fig.~\ref{fig:sdrg_blocks}) : the backward Brownian motion $U(L-y)$ starting at the end-point $U(L)$ reaches its maximum $U(L)+V_3'=U(L-l_3')$ at position $(L-l_3')$ and then reaches 
 $U(L)+V_3'-V_3''=U(L-l_3'-l_3'')=U(r^*)$ at position $(L-l_3'-l_3'')$ without any run-up bigger than $\Gamma$
 in the backward direction, corresponding to any drawdown bigger than $\Gamma$
 in the forward direction.
 
While the positions $(\ell^*,r^*)$ of the end-points of the maximal drawdown $G$ are 
given by the same relations as in Eq. \ref{joint3}
\begin{eqnarray}
 l_1 && \equiv l_1'+l_1'' =  \ell^*
\nonumber \\
 l_2 &&  = r^*-\ell^* 
\nonumber \\
 l_3 && \equiv l_3'+l_3'' =  L-r^*
\label{3longrefined}
\end{eqnarray}
the position $j_{v}$ of the minimum $U_{min}$
will depend on the sector $V_1''>{G}$ or $V_1''<{G}$ of the left boundary block ${\cal E}_{{G}} ( V_1', l_1' ; V_1'', l_1'')  $
\begin{eqnarray}
j_v
= \begin{cases}
l_1' \ \ \ \ \ \ \ \ \ \ \ \ \ \ \ \ \ \ \ \ \ \ \ \ \ \  \ \ \ \ \ \ \ \text{ if } \ \ 0<V_1'< {G}<V_1''
\\
r^*=l_1'+l_1''+l_2 =l_1+l_2\ \ \text{ if } \ \ 0<V_1' < V_1'' < {G} 
\end{cases}
\label{betarUmin}
\end{eqnarray}
and similarly, the position $j_h$ of the maximum $U_{max}$ 
will depend on the sector $V_3''>{G}$ or $V_3''<{G}$ of the right boundary block ${\cal E}_{{G}} ( V_3', l_3' ; V_3'', l_3'')  $
\begin{eqnarray}
j_h
= \begin{cases}
L-l_3' \ \ \ \ \ \ \ \ \ \ \ \ \ \ \ \ \ \ \ \ \ \ \ \  \ \ \ \ \ \ \ \ \ \ \ \ \ \   \text{ if } \ \ 0<V_3'< {G}<V_3''
\\
\ell^*=L-l_3'-l_3''-l_2=L-l_3-l_2 \ \ \text{ if } \ \ 0<V_3' < V_3'' < {G} 
\end{cases}
\label{alphalUmax}
\end{eqnarray}

To obtain the joint probability distribution $\mathcal{P}^{cano}_L(\ell^*,r^*,j_h,j_v)$ of the four positions $(\ell^*,r^*,j_h,j_v)$, one needs to distinguish the four sectors based on Eqs \ref{betarUmin} and \ref{alphalUmax} as follows.
\\
(i) $\mathcal{F}_l=\mathcal{F}_r=1$ (HV class):
as described in the main text, this case corresponds to $j_h=\ell^*$ and $j_v=r^*$
and thus to the sectors $V_1''<G$ and $V_3''<G$.
 The joint distribution of the four positions then reduces to
\begin{align}
    P^{cano[11]}_L(\ell^*,r^*,j_h,j_v) = \theta(r^*-\ell^*)\delta(j_h-\ell^*)\delta(j_v-r^*) 
    p^{cano[11]}_L(\ell^*,r^*)
\end{align}
where $p^{cano[11]}_L(\ell^*,r^*) $ only involves the probability distribution $E^-_{\Gamma}(.) $ of Eq. \ref{ErefinementSoluSectorsInteg} for the two boundary blocks
\begin{eqnarray}
p^{cano[11]}_L(\ell^*,r^*)
&& = \int_0^{+\infty} d{G}  \int_0^{+\infty} dl_1 
\int_0^{+\infty} dl_2
 \int_0^{+\infty} dl_3
{G}^2 E^-_{{G}} ( l_1) 
P_{{G}}({G},l_2)
E^-_{{G}} ( l_3) 
 \delta( l_2-(r^*-\ell^*))
\delta(l_1-\ell^*)
\delta(l_3-(L-r^*))
\nonumber \\
&& = \int_0^{+\infty} d{G}  
{G}^2 E^-_{{G}} ( \ell^*) 
P_{G}({G},r^*-\ell^*)
E^-_{{G}} ( L-r^*) 
\label{sector11reduced}
\end{eqnarray}
The Laplace transforms w.r.t to the three lengths $\ell^* $, $(r^*-\ell^*) $, and $(L-r^*) $ thus reads
\begin{eqnarray}
&& \int_0^{+\infty} d\ell^* e^{-p_1 \ell^*} \int_{\ell^*}^{+\infty} dr^* e^{-p_2 (r^*-\ell^*)} 
 \int_{r^*}^{+\infty} dL e^{-p_3(L-r^*)}
p^{cano[11]}_L(\ell^*,r^*)
= \int_0^{+\infty} d{G}  
{G}^2 {\hat E}^{[p_1]-}_{{G}}  
{\hat P}^{[p_2]}_{{G}}({G})
{\hat E}^{[p_3]-}_{{G}} 
\nonumber \\
&& = \int_0^{+\infty} d{G}  
\frac{   \tanh \left( \frac{\sqrt{p_1} {G} }{2} \right) } {\sqrt{p_1}}
\times \frac{ \sqrt{p_2}}{ \sinh({G} \sqrt{p_2} ) } \times
\frac{   \tanh \left( \frac{\sqrt{p_3} {G} }{2} \right) } {\sqrt{p_3}}
\label{sector11reducedLaplace}
\end{eqnarray}
For coinciding Laplace variables $p_1=p_2=p_3=s$, one obtains
the Laplace transform w.r.t. the length $L$ of the system
\begin{align}
\int_0^{+\infty} d\ell^*  \int_{\ell^*}^{+\infty} dr^* 
 \int_{r^*}^{+\infty} dL e^{- s L}
p^{cano[11]}_L(\ell^*,r^*)
 = \frac{1}{2s} \equiv \frac{p^{cano}_{11}}{s}
\end{align}
which corresponds to the trivial probability for any $L$
\begin{align}
\label{eq:can_p11}
p^{cano}_{11} = \frac{1}{2}
\end{align}
as it should since this is simply the probability to obtain a Hill-Valley sample where the maximum occurs before the minimum.

(ii) $(\mathcal{F}_l,\mathcal{F}_r)=(1,0)$: 
In this sector $j_h=\ell^*$ but $j_v \ne r^*$ and the joint probability of the four positions reads
\begin{align}
     P^{cano[10]}_L(\ell^*,r^*,j_h,j_v) 
     = \Theta(j_v<\ell^*<r^*)\delta(j_h-\ell^*)p^{cano[10]}_L(j_v,\ell^*,r^*)
\end{align}
with
\begin{align}
    p^{cano[10]}_L(j_v,\ell^*,r^*) = \int_0^{+\infty} d{G}   
{G}^2 {\cal E}^+_{{G}} ( j_v,\ell^*-j_v) 
P_{{G}}({G},r^*-\ell^*)
 E_{{G}}^- (  L-r^*) 
\end{align}
The Laplace transform w.r.t to the four lengths $j_v,(\ell^*-j_v),(r^*-\ell^*),(L-r^*) $ 
can be thus computed using Eqs \ref{ErefinementSoluSectorsIntegpp}
and \ref{ErefinementSoluSectorsInteg}
\begin{eqnarray}
&& \int_0^{+\infty} dj_v e^{-p_1' j_v} 
\int_{j_v}^{+\infty} d\ell^* e^{-p_1''(\ell^*-j_v)} 
\int_{\ell^*}^{+\infty} dr^* e^{-p_2 (r^*-\ell^*)} 
 \int_{r^*}^{+\infty} dL e^{-p_3(L-r^*)}
p^{cano[10]}_L(j_v,\ell^*,r^*) 
\nonumber \\
&& = \int_0^{+\infty} d{G}  
{G}^2 {\hat {\cal E}}^{[p_1',p_1'']+}_{{G}}  
{\hat P}^{[p_2]}_{{G}}({G})
{\hat {\cal E}}^{[p_3]-}_{{G}} 
\nonumber \\
&& = \int_0^{+\infty} d{G}  
 \frac{   \tanh \left( \frac{\sqrt{p_1'} {G} }{2} \right) } {\sqrt{p_1'}  \cosh( {G} \sqrt{p_1''} )   } 
\times \frac{ \sqrt{p_2}}{ \sinh({G} \sqrt{p_2} ) }
\times
\frac{   \tanh \left( \frac{\sqrt{p_3} {G} }{2} \right) } {\sqrt{p_3}}
\label{sector10reducedLaplace}
\end{eqnarray}
For coinciding Laplace variables $p_1'=p_1''=p_2=p_3=s$, one obtains
the Laplace transform w.r.t. the length $L$ of the system
\begin{eqnarray}
&& \int_0^{+\infty} dj_v 
\int_{j_v}^{+\infty} d\ell^* 
\int_{\ell^*}^{+\infty} dr^*  
 \int_{r^*}^{+\infty} dL e^{-s L}
p^{cano[10]}_L(j_v,\ell^*,r^*) 
\nonumber \\
&& = \int_0^{+\infty} d{G}   \frac{  2 \tanh^2 \left( \frac{\sqrt{s} {G} }{2} \right) } {\sqrt{s}   \sinh(2{G} \sqrt{s} ) }
=  \frac{\ln 2 - \frac{1}{2}}{s}   \equiv \frac{p^{cano}_{10}}{s}
\label{sector10reducedLaplaceweight}
\end{eqnarray}
corresponding to the non-trivial weight
\begin{align}
\label{eq:can_p10}
    p^{cano}_{10} = \ln 2-\frac{1}{2} \approx 0.1931...
\end{align}

(iii)  $(\mathcal{F}_l,\mathcal{F}_r)=(0,1)$: this sector corresponding to $j_h\ne \ell^*$ and $j_v = r^*$
 is similar to (ii) with exchanged roles between the two boundary blocks
so that the final result is the same weight as (ii)
\begin{align}
\label{eq:can_p01}
     p^{cano}_{01} = \ln 2-\frac{1}{2} \approx 0.1931...
\end{align}
Thus the fraction of samples with one long-lived spin at the IRFP for the canonical ensemble is 
$p^{cano}_{10}+p^{cano}_{01}= 2 \ln 2 -1 \simeq 0.3863$ as given in Table I.

(iv)$\mathcal{F}_l=\mathcal{F}_r=0$: This final case 
with no long-lived spins ($j_h\ne \ell^*$ and $j_v \ne r^*$) can be evaluated analogously to get
\begin{align}
\label{eq:can_p00}
    p^{cano}_{00} = \frac{3}{2}-2\ln 2\simeq 0.1137...
\end{align}
in agreement with the normalization over the four sectors 
$1= p^{cano}_{11}+p^{cano}_{10}+p^{cano}_{01}+p^{cano}_{00}$.

\subsubsection{ Joint Probabilities of the two fidelities in the Microcanonical Ensemble}

In the microcanonical ensemble, the measure that generalizes Eq. \ref{LastDecimMicro}
with its normalization of Eq. \ref{LastDecimMicroNorma}
is
\begin{eqnarray}
{\cal M}^{micro[U]}_L( V_1',l_1',V_1'',l_1''; V_2=G,l_2;V_3',l_3',V_3'',l_3'') 
&& = G^2  \mathcal{E}_{G}(V_1',l_1';V_1'',l_1'')
  P_{G}(G,l_2)   \mathcal{E}_{G}(V_3',l_3';V_3'',l_3'')
\nonumber \\
&& \delta(l_1'+l_1''+l_2+l_3'+l_3''-L) \delta(-V_1'+V_1''-G+V_3''-V_3'-U) \ \ \ \ \ 
\label{LastDecimMicrorefined}
\end{eqnarray}

To avoid too many repetitions with the previous subsection concerning the canonical ensemble
where we have discussed the joint distributions of the four positions $(j_h,j_v,\ell^*,r^*)$ in the various sectors,
our goal will be here to compute directly the weights of the four sectors, so we 
only need to write the Laplace transform w.r.t. the length $L$ and 
 the Fourier transform w.r.t. to the end-value $U$ of the measure of Eq. \ref{LastDecimMicrorefined}
 integrated over all the lengths as follows
 \begin{eqnarray}
&& {\hat{\cal M}}^{micro[q,p]}( V_1',   V_1'' ; V_2=G; V_3',  V_3'')
\nonumber \\
&& \equiv \int_{-\infty}^{+\infty} dU e^{i q U} \int_0^{+\infty} dL e^{-p  L} \int_0^{+\infty} dl_1' \int_0^{+\infty} dl_1'' \int_0^{+\infty} dl_2 
 \int_0^{+\infty} dl_3' \int_0^{+\infty} dl_3'' 
 {\cal M}^{micro[U]}_L( V_1',l_1',V_1'',l_1''; V_2=G,l_2;V_3',l_3',V_3'',l_3'') 
\nonumber \\
&& = {G} {\hat {\cal E}}^{[p,p]}_{{G}} ( V_1' ; V_1'')
{\hat P}_{{G}}^{[p]}({G})
{G} {\hat {\cal E}}^{[p,p]}_{{G}} ( V_3' ; V_3'')
e^{i q (- V_1'+V_1''-{G}+V_3''-V_3' ) }
\nonumber \\
&&= \left[ {G} {\hat {\cal E}}^{[p,p]}_{{G}} ( V_1' ; V_1'') e^{i q (- V_1'+V_1'' ) } \right]
\times \frac{ \sqrt{p} e^{-i q {G}} }{ \sinh({G} \sqrt{p} ) }
\times \left[ {G} {\hat {\cal E}}^{[p,p]}_{{G}} ( V_3' ; V_3'') e^{i q (V_3''-V_3' ) } \right]
\label{jointLaplace6microq}
\end{eqnarray}
where the normalization of Eq. \ref{LastDecimMicroNorma} translates for ${\hat{\cal M}}^{micro[q,p]} $ into 
\begin{eqnarray}
&& \int_0^{+\infty} d{G} \int_0^{{G}} dV_1'  \int_{V_1'}^{\infty} dV_1'' \int_0^{{G}} dV_3'  \int_{V_3'}^{\infty} dV_3''
{\hat{\cal M}}^{\text{micro}[q,p]}( V_1',   V_1'' ; V_2={G}; V_3'',  V_3')
\nonumber \\
&& \equiv  \int_0^{+\infty} dL e^{- p L} \int_{-\infty}^{+\infty} dU e^{i q U}  \frac{e^{- \frac{U^2}{4 L}}} {\sqrt{4 \pi L}} 
= \int_0^{+\infty} dL e^{- (p+q^2) L} = \frac{1}{p+q^2}
\label{jointLaplace6microqnorma}
\end{eqnarray}

In Eq. \ref{jointLaplace6microq}, the boundary building blocks that appear read in the two sectors
\begin{eqnarray}
{G} {\hat {\cal E}}^{[p,p]}_{{G}} ( V' ; V'') e^{i q (V''-V' ) }
= \begin{cases}
\frac{ \sqrt{p} \sinh( \sqrt{p} [ {G} -V'])}{ \sinh^2 ( \sqrt{p}  {G} )}
  e^{ - (V''-{G})  \sqrt{p} \coth ({G} \sqrt{p} ) } e^{i q (V''-V' ) }
 \ \ \text{ if } \ \ 0<V'< {G}<V''
\\
\frac{ \sqrt{p} \sinh( \sqrt{p} [V'' -V'])} { \sinh^2( \sqrt{p} V'')}  e^{i q (V''-V' ) }
\ \ \ \ \ \ \ \ \ \ \ \ \ \ \ \ \ \ \ \ \ \ \ \ \ \ \text{ if } \ \ 0<V' < V'' < {G} 
\end{cases}
\label{ErefinementSoluq}
\end{eqnarray}
with the corresponding 
integration over the possible $(V',V'')$ within each sector yields
\begin{eqnarray}
e_{G}^{[q,p]+} && \equiv  \int_0^{G} dV' \int_{{G}}^{+\infty}  dV''
{G} {\hat {\cal E}}^{[p,p]}_{{G}} ( V' ; V'') e^{i q (V''-V' ) }
\nonumber \\
&& =
\frac{ \sqrt{p} }{ \sinh^2 ( \sqrt{p}  {G} )}
\left[ \int_0^{{G}} dV' \sinh( \sqrt{p} [ {G} -V'])e^{i q ({G}-V' ) } \right]
\left[ \int_{{G}}^{+\infty}  dV''
  e^{ - (V''-{G})  \sqrt{p} \coth ({G} \sqrt{p} ) } e^{i q (V''-{G}) } \right]
  \nonumber \\
  && =\frac{\sqrt{p}}{(p+q^{2})\sinh(\sqrt{p}{G})}
\left[e^{iq{G}}-\frac{\sqrt{p}}{\sqrt{p}\cosh(\sqrt{p}{G})-iq\sinh(\sqrt{p}{G})}\right]
      \label{ErefinementSoluq+}
\end{eqnarray}
and
\begin{eqnarray}
e_{G}^{[q,p]-} &&\equiv   \int_0^{G} dV'' \int_0^{V''} dV'
{G} {\hat {\cal E}}^{[p,p]}_{{G}} ( V' ; V'') e^{i q (V''-V' ) }
\nonumber \\
&& =\sqrt{p} \int_0^{G} dV'' \frac{  1} { \sinh^2( \sqrt{p} V'')}
\int_0^{V''} dV'  \sinh( \sqrt{p} [V'' -V'])  e^{i q (V''-V' ) }
\nonumber \\
 && = \frac{1}{p+q^2} \left[ i q +\sqrt{p} \coth ({G} \sqrt{p} ) - \frac{\sqrt{p}}{\sinh ({G} \sqrt{p} )} e^{i q {G}} \right]
\label{ErefinementSoluq-}
\end{eqnarray}
while their sum is simpler 
\begin{eqnarray}
e_{G}^{[q,p]} && \equiv e_{G}^{[q,p]+} +e_{G}^{[q,p]-} 
 =\frac{1}{\sqrt{p}\coth(\sqrt{p}{G})-iq}
      \label{ErefinementSoluqsum}
\end{eqnarray}

As a consequence
it is more convenient to keep the two functions $e_{G}^{[q,p]-} $ and $e_{G}^{[q,p]} $, while $e_{G}^{[q,p]+} $ 
is replaced by the difference
\begin{eqnarray}
e_{G}^{[q,p]+} = e_{G}^{[q,p]} - e_{G}^{[q,p]-} 
      \label{ErefinementSoluq+diff}
\end{eqnarray}
in the following measures associated to the four sectors
\begin{eqnarray}
m^{[q,p]}_{11} && \equiv  \int_0^{+\infty} d{G} \ e_{G}^{[q,p]-}
\times \frac{ \sqrt{p} e^{-i q {G}} }{ \sinh({G} \sqrt{p} ) }
\times e_{G}^{[q,p]-}
\nonumber \\
m^{[q,p]}_{01} && \equiv \int_0^{+\infty} d{G} e_{G}^{[q,p]-}
\times \frac{ \sqrt{p} e^{-i q {G}} }{ \sinh({G} \sqrt{p} ) }
\times e_{G}^{[q,p]+}
= \int_0^{+\infty} d{G} e_{G}^{[q,p]-}
\times \frac{ \sqrt{p} e^{-i q {G}} }{ \sinh({G} \sqrt{p} ) }
\times \left[e_{G}^{[q,p]} - e_{G}^{[q,p]-}  \right]
\nonumber \\
m^{[q,p]}_{10} && \equiv \int_0^{+\infty} d{G} e_{G}^{[q,p]+}
\times \frac{ \sqrt{p} e^{-i q {G}} }{ \sinh({G} \sqrt{p} ) }
\times e_{G}^{[q,p]-} = m^{[q,p]}_{01} 
\nonumber \\
m^{[q,p]}_{00} && = \int_0^{+\infty} d{G} e_{G}^{[q,p]+}
\times \frac{ \sqrt{p} e^{-i q {G}} }{ \sinh({G} \sqrt{p} ) }
\times e_{G}^{[q,p]+}
= \int_0^{+\infty} d{G} 
 \frac{ \sqrt{p} e^{-i q {G}} }{ \sinh({G} \sqrt{p} ) }
\times \left[ e_{G}^{[q,p]} - e_{G}^{[q,p]-} \right]^2
\label{microqp4sectors}
\end{eqnarray}
with the normalization
\begin{eqnarray}
&& m^{[q,p]}_{11} + m^{[q,p]}_{10} + m^{[q,p]}_{01}+m^{[q,p]}_{00} 
\nonumber \\
&& =  \int_0^{+\infty} d{G} 
 \frac{ \sqrt{p} e^{-i q {G}} }{ \sinh({G} \sqrt{p} ) }
\left( \left[e_{G}^{[q,p]-}\right]^2 + 2 e_{G}^{[q,p]-}\left[e_{G}^{[q,p]} - e_{G}^{[q,p]-}  \right]
+ \left[ e_{G}^{[q,p]}  \right]^2 + \left[  e_{G}^{[q,p]-} \right]^2 -2 e_{G}^{[q,p]}  e_{G}^{[q,p]-}
\right)
\nonumber \\
&& =  \int_0^{+\infty} d{G} 
 \frac{ \sqrt{p} e^{-i q {G}} }{ \sinh({G} \sqrt{p} ) }
 \left[ e_{G}^{[q,p]}  \right]^2 
 =  \int_0^{+\infty} d{G} 
 \frac{ \sqrt{p} e^{-i q {G}} }{ \sinh({G} \sqrt{p} ) }
 \left[ \frac{1}{\sqrt{p}\coth(\sqrt{p}{G})-iq}  \right]^2 = \frac{1}{p+q^2}
 \label{microqp4sectorsSUM}
\end{eqnarray}
in agreement with Eq. \ref{jointLaplace6microqnorma}.



The integral over ${G}$ needed to obtain the measure $m^{[q,p]}_{11} $ of Eq. \ref{microqp4sectors} can be explicitly computed
\begin{eqnarray}
m^{[q,p]}_{11} && = \int_0^{+\infty} d{G} e_{G}^{[q,p]-}
\times \frac{ \sqrt{p} e^{-i q {G}} }{ \sinh({G} \sqrt{p} ) }
\times e_{G}^{[q,p]-}
\nonumber \\
&& = \int_0^{+\infty} d{G} 
 \frac{ \sqrt{p} e^{-i q {G}} }{ \sinh({G} \sqrt{p} ) } \times \left(  \frac{1}{p+q^2} \left[ i q +\sqrt{p} \coth ({G} \sqrt{p} ) - \frac{\sqrt{p}}{\sinh ({G} \sqrt{p} )} e^{i q {G}} \right]\right)^2
\nonumber \\
&& = \frac{1-i \pi \tanh \left(\frac{\pi q}{2\sqrt{p}}\right)}{2(p+q^2)}
+\frac{2 i q\sqrt{p}}{(p+q^2)^{2}}
\label{microqp11}
\end{eqnarray}
as well as the Fourier-inversion with respect to $q$ 
\begin{eqnarray}
m^{[U ,p]}_{11} = \int_{-\infty}^{+\infty} \frac{dq}{2\pi} e^{-i q U} m^{[q,p]}_{11}
= \frac{e^{-\sqrt{p}|U|}}{4\sqrt{p}}
+\frac{\sinh(\sqrt{p}U)}{2\sqrt{p}}\ln \left(1-e^{-2\sqrt{p}|U|}\right)
\label{microUp11}
\end{eqnarray}
and then the Laplace-inversion with respect to $p$
to obtain the real-space measure $m_{11}^{U,L}$ for any value $U$ and for any length $L$
\begin{eqnarray}
m_{11}^{[U,L]} && = \frac{1}{4\sqrt{\pi L}}\left\{
\big(1-\text{sgn}U\big)e^{-\frac{U^2}{4L}}
+\text{sgn}U\sum_{m=1}^{\infty}\frac{e^{-(2m+1)^{2}\frac{U^2}{4L}}}{m(m+1)}
\right\}
\label{microUL11}
\end{eqnarray}

The probability $p^{micro[U,L]}_{11} $ of the sector $[11]$ is then obtained by dividing by the normalization
$ \frac{e^{- \frac{U^2}{4 L}}} {\sqrt{4 \pi L}} $ of Eq. \ref{LastDecimMicroNorma}
\begin{eqnarray}
p^{micro[U,L]}_{11}  \equiv \frac{m_{11}^{[U,L]} }{ \frac{e^{-\frac{U^2}{4L}}}{\sqrt{4\pi L}} }
&& = \frac{1-\operatorname{sgn}U}{2}
+\frac{\operatorname{sgn}U}{2}\sum_{m=1}^{\infty}\frac{e^{-m(m+1)\frac{U^2}{L}}}{m(m+1)}
\label{pmicroUL11}
\end{eqnarray}
For the microcanonical ensemble at criticality $U=0$, this probability reduces to the trivial value
\begin{align}
\label{eq:micro_p11}
   p^{micro[U=0,L]}_{11} = \frac{1}{2}
\end{align}
as it should, since this is simply the probability to obtain a Hill-Valley sample where the maximum occurs before the minimum, while Eq. \ref{pmicroUL11} for $U \ne 0$ gives the probability to see 
the two fidelities equal to unity in finite samples off-criticality $U \ne 0$.



Since $m^{[q,p]}_{11} $ has been computed in Eq. \ref{microqp11},
 to compute $m^{[q,p]}_{01}  $, it is actually simpler to focus on 
the following sum (see Eq. \ref{microqp4sectors})
\begin{eqnarray}
&&m^{[q,p]}_{01} + m^{[q,p]}_{11} = \int_0^{+\infty} d{G} e_{G}^{[q,p]-}
\times \frac{ \sqrt{p} e^{-i q {G}} }{ \sinh({G} \sqrt{p} ) }
\times e_{G}^{[q,p]}
\nonumber \\
&& 
= \int_0^{+\infty} d{G} 
 \frac{ \sqrt{p} e^{-i q {G}} }{ \sinh({G} \sqrt{p} ) }
 \times \frac{1}{p+q^2} \left[ i q +\sqrt{p} \coth ({G} \sqrt{p} ) - \frac{\sqrt{p}}{\sinh ({G} \sqrt{p} )} e^{i q {G}} \right]
\times \frac{1}{\sqrt{p}\coth(\sqrt{p}{G})-iq}
\label{microqp01sumexpli}
\end{eqnarray}
However this integral over ${G}$ cannot be explicitly computed in contrast to
Eq. \ref{microqp11}, so let us compute the Fourier-inversion that depends on the sign of $U$
\begin{eqnarray}
m^{[U,p]}_{01} + m^{[U,p]}_{11}
&& \equiv \int_{-\infty}^{+\infty} \frac{dq}{2\pi} e^{-i q U} \left[m^{[q,p]}_{01} + m^{[q,p]}_{11}\right]
\nonumber \\
&& =
\begin{cases}
\displaystyle
\int_{0}^{\infty}d{G} e^{- {\sqrt p} U \coth({\sqrt p }{G})} \Big[1-2\cosh({\sqrt p}{G})
e^{- {\sqrt p} {G} \coth({\sqrt p}{G})}\Big] & \text{ if $U\ge 0$}
 \\
\displaystyle \int_{|U|}^{\infty}d{G} 
\left[ \frac{\sinh\big({\sqrt p}({G}-U)\big)}{\sinh({\sqrt p}{G})} 
- 2 \cosh({\sqrt p}{G}) e^{- (U+{G}){\sqrt p}\coth({\sqrt p}{G})}\right]& \text{ if $U< 0$}
\end{cases}
\label{microUp01sumexpli}
\end{eqnarray}
while the special case $U=0$ corresponding to the critical point 
 can be rewritten using the change of variables $g=G{\sqrt p}$
\begin{eqnarray}
m^{[U=0,p]}_{01} + m^{[U=0,p]}_{11}
&&  =
\int_{0}^{\infty}d{G}  \Big[1-2\cosh({\sqrt p}{G})
e^{- {\sqrt p} {G} \coth({\sqrt p}{G})}\Big] 
\nonumber \\
&& = \frac{1}{\sqrt{p} } \int_{0}^{\infty}dg  \Big[1-2\cosh(g)
e^{- g \coth (g)}\Big] 
\label{microUzerop01}
\end{eqnarray}
so that the Laplace-inversion gives
\begin{eqnarray}
m_{01}^{[U=0,L]} + m_{11}^{[U=0,L]}
&& = \frac{1}{\sqrt{\pi L} } \int_{0}^{\infty}dg  \Big[1-2\cosh(g)
e^{- g \coth(g) }\Big] 
\label{microUzeroL01}
\end{eqnarray}

Finally, the sum of the corresponding probabilities after dividing by the normalization $\frac{1}{\sqrt{4 \pi L} } $ of Eq. \ref{LastDecimMicroNorma}  reduce to
\begin{eqnarray}
p^{micro[U=0,L]}_{01} + p^{micro[U=0,L]}_{11}
= \frac{ m_{01}^{[U=0,L]} + m_{11}^{[U=0,L]}} {\frac{1}{\sqrt{4 \pi L} } }
&&   = 2 \int_{0}^{\infty}dg  \Big[1-2\cosh(g)
e^{- g \coth(g) }\Big] 
\label{pmicroUzeroL01sum}
\end{eqnarray}

Using $p^{micro[U=0,L]}_{11} =\frac{1}{2}$ of Eq. \ref{eq:micro_p11}, the final result for the probability of the sector $[01]$ reads
\begin{eqnarray}
p^{micro[U=0,L]}_{01} 
&&   = 2 \int_{0}^{\infty}dg  \Big[1-2\cosh(g)e^{- g \coth(g) }\Big] - \frac{1}{2} \simeq 0.244
\label{pmicroUzeroL01}
\end{eqnarray}
and also gives the probability  
$p^{micro[U=0,L]}_{10}   $ of the sector $[10]$ by symmetry,
while the probability of the remaining sector $[00]$
is then obtained via the normalization
\begin{eqnarray}
p^{micro[U=0,L]}_{00}   && = 1- p^{micro[U=0,L]}_{11}   -p^{micro[U=0,L]}_{10} 
-p^{micro[U=0,L]}_{01} 
\nonumber \\
&&   = \frac{3}{2} - 4 \int_{0}^{\infty}dg  \Big[1-2\cosh(g)e^{- g \coth(g) }\Big] \simeq 0.012
\label{pmicroUzeroL00}
\end{eqnarray}
and is thus much smaller than the other sectors as summarized in Table I of the main text.

\subsection{Details of the numerical calculations}
For the numerical calculations, the random variables $h_j$ and $X_j$ are sampled from uniform distribution in the interval $(0,2)$.
The sampling procedure of the microcanonical and the canonical ensembles and the calculation of fidelities $\mathcal{F}_{l,r}$ follow the same method as in reference \cite{kantha_strong_2026}.

\subsubsection{Determination of local coherence time}
To determine the coherence times of the hill, valley and the boundary spin, we use the following common convention. For each sample, we compute the running time-average of the infinite-temperature autocorrelator defined in Eq. \ref{eq: autocorrelator} in a single-decade time window. The coherence time $\tau_j$ is then defined to be the first time $t$ when the window-averaged autocorrelator reaches a threshold $\epsilon$ that we choose to be $0.01$. We have confirmed that the results presented do not vary appreciably with the details of this convention.
\\
\textit{Defintion of the Plateau in Fig.\ref{fig:autocorr_hill}}: The plateau is identified on the disorder-averaged hill autocorrelator $\overline{\mathcal{A}^\infty_{j_h}}(t)$, smoothed with a one-decade running mean in $\log_{10} t$. Before $\mathcal{A}^{\infty}_{j_h}$ reaches the coherence time, we identify points with $|d\mathcal{A}/d\ln t| < 0.06$. The plateau is the longest consecutive run of such points over which $\mathcal{A}$ varies by at most 0.05. It is drawn at the mean value of that run and extended by 1 in $\ln t$ on both sides.

\end{document}